\documentclass[preprint,12pt]{elsarticle}
\journal{}
\usepackage[dvipsnames]{xcolor}
\usepackage{amsthm}

\newtheorem{remark}{Remark}
\newtheorem{assumption}{Assumption}
\newtheorem{proposition}{Proposition}
\usepackage[margin=2.5cm]{geometry}
\usepackage{fix-cm}
\usepackage[utf8]{inputenc}
\usepackage{mathbbol} 
\usepackage{amsfonts}
\usepackage{amssymb}
\usepackage{mathrsfs}
\usepackage{amsmath}
\usepackage{multicol}
\usepackage{graphicx}
\usepackage{epstopdf}
\usepackage[]{color}
\usepackage{amssymb}
\usepackage[version=4]{mhchem}
\usepackage{lettrine}
\usepackage{siunitx}
\usepackage{tikz}
\usetikzlibrary{arrows.meta,shapes.geometric}
\usepackage{booktabs}
\usepackage{url}
\usepackage{soul}
\usepackage{multirow}
\usetikzlibrary{shapes,arrows,positioning,calc}
\makeatletter
\let\@elsarticlemyfooter\relax
\makeatother
\usepackage{longtable,tabularx}
\usepackage{lettrine}

\begin{document}

\begin{frontmatter}



\title{High-Gain Observer-Based Output-Feedback Control for Trajectory Tracking: Application to Civil Aircraft Landing}

\author[1]{Nabarun Ghosh\corref{cor1}}
\ead{nabarunghosh@iitb.ac.in} 
\cortext[cor1]{Corresponding author.}
\author[2]{Arnab Maity}
\ead{arnab@aero.iitb.ac.in} 
\affiliation{organization={Department of Aerospace Engineering, Indian Institute of Technology Bombay},
            city={Mumbai},
            postcode={400076},
            state={Maharashtra},
            country={India}}


\begin{abstract}
Precise vision-aided positioning and navigation are crucial for safe autonomous landing maneuvers; accurate runway detection and localization of aircraft relative to the runway are necessary for such operations. Most aircraft rely on the Global Navigation Satellite System (GNSS); these signals are not available in certain environments and are vulnerable to jamming and spoofing. Airports in remote areas do not have an instrument landing system (ILS) to assist the pilot by providing deviations of the aircraft relative to the runway touchdown point. This paper proposes an approach for visual estimation of the deviations of the aircraft with respect to an unknown runway. A combination of visual features and known camera velocity from the inertial reference system (IRS) is used to design a reduced-order high-gain observer for the approach and glideslope phases during landing. A scheme is presented to select relevant visual features from multiple available features obtained from a runway segmentation method. This is based on the perspective view of the runway from the aircraft during the landing maneuver. It is evaluated on a realistic landing scenario generated from synthetic images for a conventional trajectory of a civil aircraft landing. The feature tracking using the Kanade-Lucas-Tomasi (KLT) algorithm is initialized using the proposed feature extraction method from runway masks, running in parallel. The estimated deviations from the observer can be used for output feedback. The closed-loop stability of the output-feedback system is established using input-to-state stability (ISS) analysis. The nominal tracking error is shown to be ISS with respect to the observer estimation error, and the stability of the overall system is also proven using Lyapunov theory. Results show that the estimated deviations are well within the limits defined by a set of constraints for landing of a civil aircraft.
\end{abstract}



\end{frontmatter}

\section{Introduction}\label{sec:intro}

\subsection{Motivation}
\lettrine{A}{ircraft} manufacturers in the near future wish to develop autonomous landing solutions capable of operating in global navigation satellite system (GNSS)-denied environments. There is a growing need for emergency landing methods that do not rely on an instrument landing system (ILS). Such systems are expensive, and many airports are not equipped with them. The approach proposed in this work also remains usable when the global positioning system (GPS) signal is lost. It relies on vision sensor information together with measurements from the inertial reference system and assumes that the aircraft velocity and its orientation with respect to the ground are measured with sufficient accuracy. This provides analytical redundancy and thereby increases the reliability of the landing in environments without ground-based landing aids \cite{goupil2015overview}. In low visibility conditions or at night, the scheme can be applied with infrared cameras.

Small airports, particularly those located in remote locations, might not have ILS. Furthermore, the availability and reliability of GNSS systems are not always guaranteed, particularly in areas where satellite signals are degraded or denied. These limitations motivate the development of autonomous landing approaches that do not rely on external navigation infrastructure. One approach is to integrate vision sensor measurements acquired from onboard cameras with measurements from the inertial reference system (IRS). The advent of high-resolution cameras with significant development in computer vision and image processing techniques has made vision-based navigation a viable option in aircraft landing applications. Moreover, for civil aircraft maneuvers, the information obtained from onboard sensors, like the gyroscope and accelerometer, is considered sufficiently accurate. In this framework, the vision-based navigation system estimates the relative position of the aircraft with respect to the runway touchdown point. The resulting deviations are then fed into the flight control system. This approach is commonly referred to as position-based visual servoing \cite{chaumette2006visual}. Due to these factors, the use of the dynamics of relevant visual features between several frames in the landing sequence is adequate to estimate the deviations of the aircraft relative to the runway. A wide range of vision sensors are available, ranging from infrared stereo vision, RGB, monocular cameras, etc. Among them, the monocular camera is capable of detecting objects from long distances and is also affordable. 

\subsection{Literature Review}
In general, there are two broad categories of visual servoing techniques. The first category is called image-based visual servoing (IBVS), and the second category is called position-based visual servoing (PBVS). IBVS involves directly controlling the coordinates of the visual features in the image plane, whereas PBVS consists of using measurements of the visual features to estimate the pose of the camera.

Several IBVS solutions have been explored for the autonomous landing of an aircraft in the last decade. Guidance solutions based on IBVS were proposed in \cite{azinheira2008image, le2009nonlinear, burlion2020aircraft}, and they ensure the aircraft follows a reference trajectory. Some of the solutions use the coordinates of lines detected by the Hough transform (HT) method. The Hough transform is not a very robust method for line detection at long range, and most landing operations start at a minimum of 5 kms range from the runway touchdown point. In a similar way, another method, which relies on IBVS, makes use of the runway centerline and touchdown point coordinates as in \cite{victor2013landing, coutard2011automatic, gibert2013landing}. It requires a new formulation for the execution of guidance laws. This poses a challenge for the certification of such guidance laws by regulatory authorities in commercial applications, thereby increasing the cost of the solution. The certification aspect of aircraft is a major factor to be considered while developing the guidance and control laws. Hence, such solutions that are based on IBVS are not considered to be ideal. Due to the aforementioned reasons, PBVS solutions have gained a lot of interest and are briefly described in the sequel.


Solutions based on PBVS provide three-dimensional (3D) deviations for guidance of the aircraft. It usually consists of two different stages: the first stage is to estimate the deviations of the aircraft relative to a runway touchdown point. The second stage is to use these deviations as feedback in the guidance law to track a reference glideslope trajectory. It is crucial to understand that the information from the vision sensor only gives a two-dimensional (2D) view. Knowledge of the 3D deviations is required to control the aircraft during the approach and glideslope phases of the landing maneuver. Stereo vision can be used to estimate the 3D deviations of the aircraft \cite{trisiripisal2006stereo, strydom2014visual}. However, it is a difficult task in an industrial context. The reason being, the landing approach starts at a long range from the start of the runway, 
making precise camera calibration essential for accurate depth estimation. One solution proposed was to use the width of the runway to estimate the deviations \cite{gui2013airborne}, but this work considers an unknown runway, in which case the use of geometrical relations is not possible. Some of the other solutions utilize a monocular camera and its motion \cite{karagiannis2005new, dahl2005linear, giordano20083d}. The majority of these works used a single point in the image. Moreover, there are very few works that apply it to the landing operation of aircraft. 



The solution presented in \cite{gibert2018visual} to estimate the deviations of the aircraft relative to the runway utilized a monocular camera and its motion. It consists of using a state observer that requires information from onboard sensors, which involve an inertial measurement unit (IMU) and a monocular camera. The information of image points available from the monocular camera corresponds to the perspective projection of the 3D world points. The difficulty lies in estimating the 3D deviations from the 2D measurements. Relevant works in this area can be found in \cite{gibert2015new, gibert2015nonlinear}. An extended observer solution for multiple points was presented in \cite{gibert2015new}, and high-gain and sliding mode observer solutions were proposed in \cite{gibert2015nonlinear} to estimate deviations during aircraft landing. These solutions guarantee observability during landing, but do not provide a formal convergence proof. Further, no application of real-image processing experiments was found. A solution based on a virtual reference frame provided a much simplified formulation of the problem in \cite{gibert2018visual}. Although it presented a reduced-order observer, the stability of the overall closed-loop system was not provided. Also, the results of the estimated deviations were not tested in a closed-loop system.


Our previous work presented an adaptive unscented Kalman filter (UKF) formulation that utilized camera, IMU, and barometric sensor measurements to find the aircraft-to-runway relative distance, in a conference paper \cite{ghosh2025adaptive}. The runway front corners and the vanishing point were assumed to be available as measurements. Similarly, a delayed error-state Kalman filter was proposed in \cite{grof2022positioning} to estimate the aircraft position, velocity, orientation, and sensor biases using IMU, camera, and barometric sensor measurements. The majority of works in this direction employed IMU and camera-based runway-relative positioning of the aircraft. These methods considered GPS-denied environments and were used to detect GPS and ILS faults \cite{grof2019runway, grof2021voting}. In \cite{watanabe2019vision, watanabe2020fault}, an unknown runway was considered, and the relative position of the aircraft with respect to the runway was calculated by applying an image trigger signal. This compensated for the image processing delay; it was further extended to a fault-tolerant navigation system during the final approach by implementing fault detection onboard.

An approach to estimate aircraft position relative to the runway with only monocular cameras using optical flow was proposed in \cite{hiba2021optical}. However, it considered the runway size to be known. In \cite{weiss2013monocular}, a GPS-denied navigation method fusing camera and IMU measurements within a navigation filter was evaluated. Although the method estimated accelerometer and gyroscope biases, it required hundreds of reference points. An approach for estimating UAV location using prior information about known landmarks was presented in \cite{huang2017observability}; nevertheless, IMU biases were not accounted for. An infrared-based inertial navigation system, an altimeter, and a barometer were considered for aircraft landing in \cite{zhang2019infrared, beier2004simulation}. It also utilized airport terrain data for runway projection on the image plane. The resulting position accuracy was evaluated through comparisons with other algorithms, demonstrating its superior performance. An infrared-visible dual-band image fusion framework that improved adaptability to adverse weather conditions was proposed in \cite{dai2026infrared}. These algorithms were specifically designed for low visibility conditions and GPS-denied navigation. A multi-sensor fusion extended Kalman filter (MSF-EKF) was presented in \cite{lynen2013robust} to handle delayed measurements from more than one sensor and was also tested in outdoor navigation supported by a simultaneous localization and mapping (SLAM) system. In \cite{joo2008vision}, an EKF method with delayed image measurements was proposed, where the aircraft was equipped with GPS and IMU sensors. A rover moving along the runway was used to monitor the aircraft's motion using a monocular camera. Bearing measurements and rover-position information were transmitted wirelessly, resulting in most of the measurement delay. The measurements obtained from the onboard sensors and the external source were then fused using an EKF. In \cite{cappello2016low}, navigation and guidance systems for three different multi-sensor data fusion architectures were studied for small remotely piloted aircraft systems. It explored synergies achievable by the combination of GNSS, IMU, and vision sensors. A vision-aided navigation pipeline for vertical take-off and landing (VTOL) aircraft in urban air mobility scenarios was presented in \cite{miccio2025vision}. It used a two-camera system: a forward-looking camera and a downward-looking camera to keep the vertiport within the camera's field-of-view throughout the approach trajectory.   

For runway localization, a single image was used, and features were analyzed by matching those in the captured image to its mirrored version in \cite{schertler2017method}. The runway centerline was then determined from the matched features. There are two main categories of runway localization: feature-based and template-based methods for image processing \cite{gong2006survey}. These methods rely on accurate knowledge of visual features, like boundary markings, threshold markers, touchdown regions, etc. Further, these models need to be selected according to the time of day and weather conditions. 


\subsection{Contribution}
%
The existing approaches for runway localization involve a trade-off between robustness under significant viewpoint variations and onboard computational burden on the aircraft. To address this gap, the current work proposes a hybrid runway feature extraction scheme that exploits features from two complementary algorithms. In addition, by using the extracted features, this work presents a methodology for estimating the aircraft’s longitudinal and lateral deviations relative to the runway using only two reference points. The proposed framework assumes that aircraft velocity and attitude measurements are available with high accuracy from an industrial-grade inertial navigation system (INS), so the observer only needs to estimate the required deviations during landing. The estimated deviations can then be used for guidance of the aircraft in the alignment and glideslope phases. The main contributions of this paper are as follows:
\begin{enumerate}
    \item A hybrid strategy for feature point extraction is proposed. This strategy includes a combination of the features obtained from the extraction algorithm, following our previous work \cite{ghosh2026efficient}, and KLT tracking results for the two feature points (runway front corners) initialized from the YOLOv8-based segmentation algorithm \cite{jocher2023ultralytics}. The YOLOv8-dependent algorithm extracts relevant feature points from runway segmentation masks, which have multiple points along the runway borderline (refer to Fig. \ref{fig:imageseg}). The two algorithms, i.e., the KLT tracker and the YOLOv8-based feature extraction, run in parallel throughout the landing operation.
    \item The exponential convergence of the reduced-order high-gain observer error to zero is theoretically established for the alignment and glideslope phases of landing. This guarantees the convergence of the estimated deviations to their true values during the maneuver. 
    %
    \item Closed-loop stability of the observer-controller system is established by combining a
    Lyapunov-based nominal tracking result with an input-to-state stability (ISS) analysis with respect to the estimation error.
    \item A comprehensive quantitative analysis of the three-dimensional deviation estimates obtained using the high-gain observer is performed by evaluating the root mean square error (RMSE) along all three deviation directions. A total variation and noise-attenuation metric is derived to validate the effectiveness of the low-pass filter used in the lateral-deviation channel to reduce noise in image-based measurements.
\end{enumerate}

\subsection{Organization}
The organization of the paper is as follows: Section \ref{sec:intro} introduces the problem and reviews the relevant literature, while Section \ref{sec:Prob_formulation} formulates the problem and defines the reference frames required to simplify the observer design. Sections \ref{sec:estimation_prob}-\ref{sec:results} present the estimation problem, control design, convergence analysis of the reduced-order observer, nominal tracking stability, closed-loop stability analysis of the observer-controller system, and simulation results with performance evaluation. Finally, Section \ref{sec:conclusions} presents the conclusions. 

\section{Problem Formulation}\label{sec:Prob_formulation}
\begin{figure}[h!]
    \centering
    \includegraphics[width=0.6\linewidth]{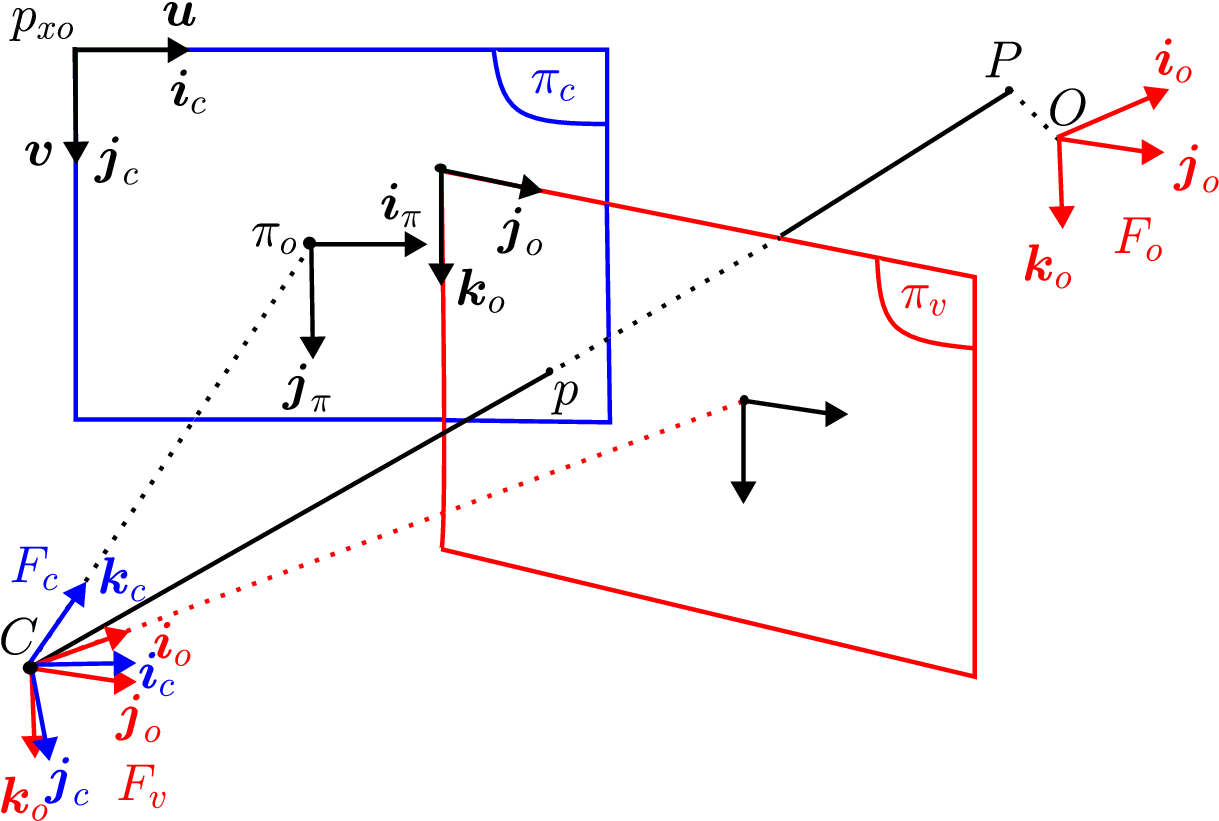}
    \caption{Reference frames along with the perspective projection of the point P.}
    \label{fig:frames}
\end{figure}
A key problem in this application is to obtain the lateral and longitudinal deviations of the aircraft with respect to the runway touchdown point, which can be addressed using an estimation approach. To do this, two feature points are used: the left and right front corner points near the threshold marker at the start of the runway. Another fact that is leveraged here is the known distance of the touchdown point from the runway threshold line. The frames required to define the problem are illustrated in Fig. \ref{fig:frames}, and the definitions of all the frames and coordinate systems are as described in \cite{gibert2018visual}. The notations used in coordinate systems for the problem formulation are defined as follows:
\begin{itemize}
    \item $F_o$ is the inertial frame $\{I\}$ with origin $O$ at the runway touchdown point.
    \item $P_o = \{P_{o1}, P_{o2}, P_{o3}\}$ is the 3D coordinate vector of the point $P$ in $F_o$.
    \item $F_c$ is the camera frame $\{C\}$ with the origin $C$ at the camera optical center.
    \item $P_c = \{P_{c1}, P_{c2}, P_{c3}\}$ is the 3D coordinate vector of the point $P$ in the camera frame $F_c$.
    \item $F_v$ is the virtual frame $\{V\}$ that maintains the same orientation as the inertial frame $\{I\}$ attached to the runway.
    \item $(p_{xo}, \mathbf{u}, \mathbf{v})$ is the pixel frame with the origin at the top left corner of the image, where $\mathbf{u}$ and $\mathbf{v}$ are the unit vectors along the $x$ and $y$-axes of the coordinate frame, respectively.  
    \item $(\pi_o, \mathbf{i}_\pi,\mathbf{j}_\pi)$ is the image frame with its origin $\pi_o$ located at the center of the image, where $\mathbf{i}_{\pi}$ and $\mathbf{j}_\pi$ are the unit vectors along the $x$ and $y$-axes of the coordinate frame, respectively.
    \item $\pi_c$ and $\pi_v$ are the camera and virtual image planes, respectively.
\end{itemize}
The general expression for the dynamics of a point $P$ (fixed in the inertial frame) in the camera frame ${F_c}$ is given as \cite{dahl2005linear}
\begin{equation*}
    \begin{bmatrix}
        \dot{P}_{c1}\\
        \dot{P}_{c2}\\
        \dot{P}_{c3}
    \end{bmatrix} = \boldsymbol{A}_c \begin{bmatrix}
        P_{c1}\\
        P_{c2}\\
        P_{c3}
        \end{bmatrix} + \boldsymbol{b}_c,
\end{equation*} 
where $\boldsymbol{A}_c \in \mathbb{R}^{3\times3}$ and $\boldsymbol{b}_c = \begin{bmatrix}
    b_{c1} & b_{c2} & b_{c3}
\end{bmatrix}^T \in \mathbb{R^3}$ represent the skew matrix of the known rotational matrix and translational velocities of the camera in the frame $F_c$, respectively. Here, the problem is that the states $P_{c1}, P_{c2}, P_{c3}$ are not measurable. The available measurement of the 3D coordinates of a point $P$ is a 2D vector $\boldsymbol{y}_c = \begin{bmatrix}
    y_{c1}\\
    y_{c2}
    \end{bmatrix} = f\begin{bmatrix}
        \frac{P_{c1}}{P_{c3}} & \frac{P_{c2}}{P_{c3}}
    \end{bmatrix}^T$, where the focal length $f$ is considered equal to 1. The virtual frame simplifies the dynamics by maintaining the virtual image plane $\pi_v$ normal to $i_o$ and parallel to the $(j_o,k_o)$ plane. Therefore, the dynamics of a point $P$ in virtual frame $F_v$ are independent of rotation and can be expressed in a simplified manner. The corner points of the runway threshold are denoted as $\boldsymbol{P}'$ and $\boldsymbol{P}''$.
    The coordinates of the point $\boldsymbol{P}'$ in the virtual frame are represented as $\begin{bmatrix}
        P_{v1}' & P_{v2}' & P_{v3}'
    \end{bmatrix}^T$. Similarly, in the camera frame $F_c$, the coordinates are denoted as $\begin{bmatrix}
        P_{c1}' & P_{c2}' & P_{c3}'
    \end{bmatrix}^T$. The transformation from the camera frame to the virtual frame is given by
    \begin{equation*}
    \begin{bmatrix}
        P_{v1}'\\
        P_{v2}'\\
        P_{v3}'
        \end{bmatrix}
     = {}^{v}\boldsymbol{R}_c \begin{bmatrix}
      P_{c1}'\\
      P_{c2}'\\
      P_{c3}'
     \end{bmatrix},
     \end{equation*} 
     where the rotation matrix ${}^v\boldsymbol{R}_c$ following the standard convention is represented by
     \begin{align*}
         {}^v\boldsymbol{R}_c &= \begin{bmatrix}
             \cos{\psi} & -\sin{\psi} & 0\\
             \sin{\psi} &  \cos{\psi} & 0\\
             0 & 0 & 1
         \end{bmatrix}\begin{bmatrix}
             \cos{\theta} & 0 & \sin{\theta}\\
             0 & 1 & 0\\
             -\sin{\theta} & 0 & \cos{\theta}
         \end{bmatrix}\begin{bmatrix}
             1 & 0 & 0\\
             0 & \cos{\phi} & -\sin{\phi}\\
             0 & \sin{\phi} & \cos{\phi}
         \end{bmatrix}\begin{bmatrix}
            0 & 0 & 1\\
            1 & 0 & 0\\
            0 & 1 & 0
         \end{bmatrix}\\
         &=\begin{bmatrix}
             r_{11} & r_{12} & r_{13}\\
             r_{21} & r_{22} & r_{23}\\
             r_{31} & r_{32} & r_{33}
         \end{bmatrix}.
     \end{align*} 
     A virtual measurement vector $\boldsymbol{y}_v$ is introduced as in \cite{gibert2018visual} and defined as
\begin{equation}
\label{eq:1}
\boldsymbol{y}_v =
\begin{bmatrix}
 \displaystyle \frac{P_{v1}'}{P_{v3}'} \hspace{0.2cm} \displaystyle \frac{P_{v2}'}{P_{v3}'} \hspace{0.2cm} \displaystyle \frac{P_{v1}''}{P_{v3}''} \hspace{0.2cm} \displaystyle \frac{P_{v2}''}{P_{v3}''}   
\end{bmatrix}^T = \begin{bmatrix}
    y_1' \hspace{0.2cm} y_2' \hspace{0.2cm} y_1'' \hspace{0.2cm} y_2''
\end{bmatrix}^T,
\end{equation} 
where $P_{v1}'$ and $P_{v1}''$ are the $x$-coordinates for the two corner points on the runway threshold in the virtual frame, $\boldsymbol{P}'$ for left and $\boldsymbol{P}''$ for right, respectively. It is similar to the 2D measurement vector $\boldsymbol{y}_c$ in the camera frame defined earlier.
The first term $y_1'=y_{v1}$ can be rewritten in terms of only the measured variables after simplification, as
\begin{equation}
\label{eq:2}
    y_{v1} = \frac{r_{11}y_{c1}' + r_{12}y_{c2}'+r_{13}}{r_{31}y_{c1}' + r_{32}y_{c2}'+ r_{33}},
\end{equation}
the terms $r_{11}$, $r_{12}$, $r_{13}$, $r_{31}$, $r_{32}$, and $r_{33}$ are defined in the rotation matrix ${}^v\boldsymbol{R}_c$. The available image measurement of the 3D point $\boldsymbol{P}'$, expressed as a 2D vector in the image plane $\pi_c$, is denoted by $\boldsymbol{y}_c'$. It is related to the 3D point through the projection given by
%
\begin{equation}
\label{eq:3}
    \boldsymbol{y}_c' = \begin{bmatrix}
        y_{c1}'\\
        y_{c2}'
    \end{bmatrix} = \begin{bmatrix}
        \frac{P_{c1}'}{P_{c3}'} & \frac{P_{c2}'}{P_{c3}'}
    \end{bmatrix}^T.
\end{equation}

\begin{remark}\label{Remark_1}
The runway is coplanar with the surface formed by $i_o$ and $j_o$ from the inertial frame. Therefore, the z-coordinates of the points $\boldsymbol{P}'$ and $\boldsymbol{P}''$ are equal in the virtual frame $F_v$, i.e. $P_{v3}'= P_{v3}''$ . Since the runway is at a constant altitude, this is a fair assumption.
\end{remark}

\begin{figure}[htbp]
    \centering    \includegraphics[width=0.7\linewidth]{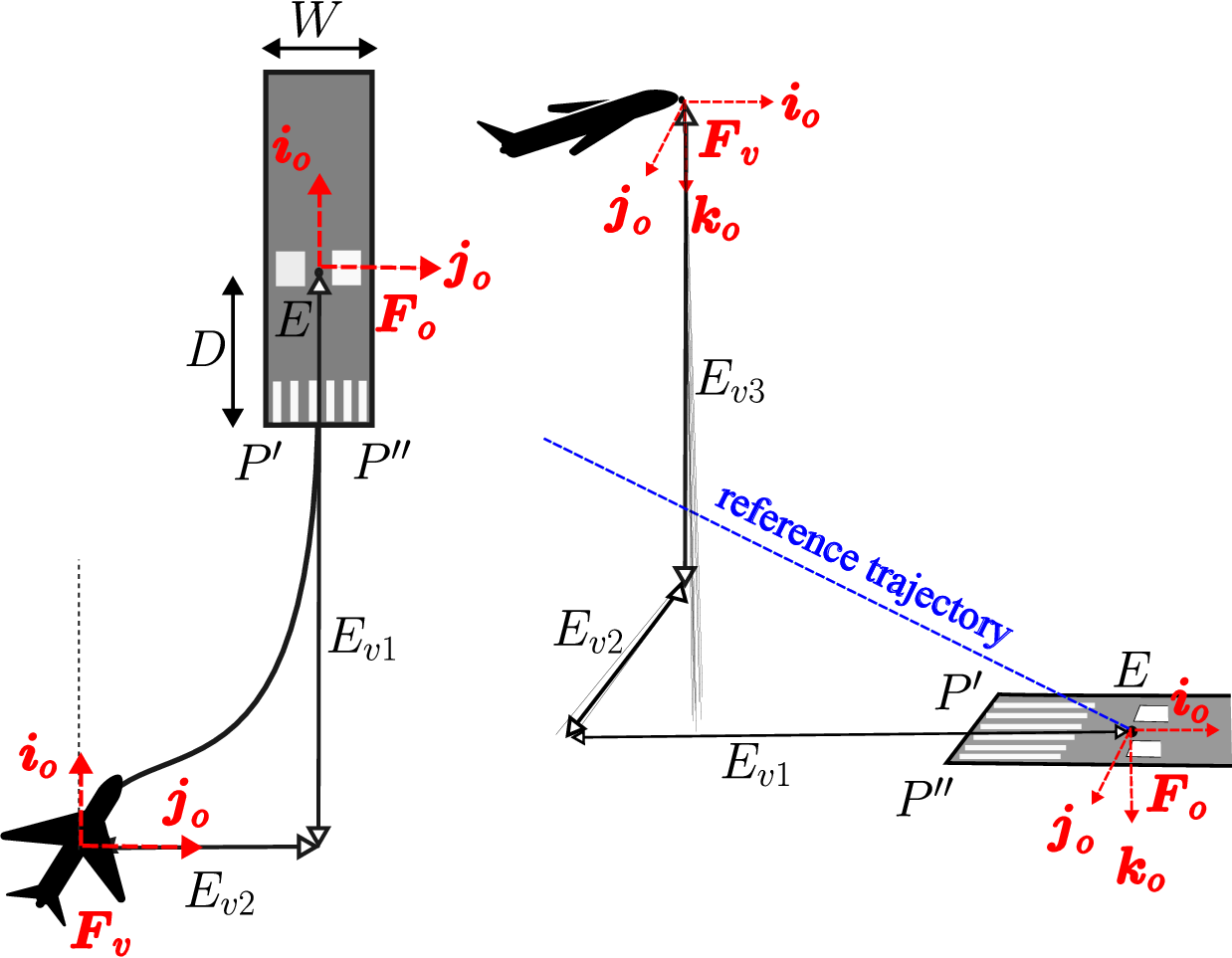}
    \caption{Illustrative diagram of an aircraft landing maneuver.}
    \label{fig:dev_not}
\end{figure}

\begin{remark}\label{Remark_2}
    The orientation of the virtual frame $F_v$ is always aligned to $F_o$, unlike the camera frame $F_c$, which rotates with the orientation of the aircraft body. The projection of a point $P$ in the frame $F_v$ lies on the virtual image plane $\pi_v$ normal to $i_o$. 
\end{remark}
The problem formulation in the virtual frame is similar to \cite{gibert2018visual}. Assuming the runway is at a constant altitude, the dynamics of the two points $\boldsymbol{P}'$ and $\boldsymbol{P}''$ in the virtual frame $F_v$ are given by 
\begin{equation}
\label{eq:4}
    \begin{bmatrix}
        \dot{P}_{v1}'\\
        \dot{P}_{v1}''\\
        \dot{P}_{v2}'\\
        \dot{P}_{v2}''\\
        \dot{P}_{v3}'
    \end{bmatrix} = -\begin{bmatrix}
        b_{v1}\\
        b_{v1}\\
        b_{v2}\\
        b_{v2}\\
        b_{v3}
    \end{bmatrix},
\end{equation} where $\boldsymbol{b}_v = [b_{v1} \hspace{0.2cm} b_{v2} \hspace{0.2cm} b_{v3}]^T$ is the velocity vector of the camera with respect to the ground expressed in the virtual frame. A key objective of this paper is to estimate the deviation vector \(\boldsymbol{E}_v = [E_{v1}\ \ E_{v2}\ \ E_{v3}]^T\), which represents the position of the runway touchdown point \(E\) in the virtual frame, as shown in Fig. \ref{fig:dev_not}. These estimates can be used in an output-feedback guidance loop to track a reference glideslope trajectory.

Let, $\boldsymbol{P}_v'=\begin{bmatrix}P_{v1}' & P_{v2}' & P_{v3}'\end{bmatrix}^T$ and $\boldsymbol{P}_v''=\begin{bmatrix}P_{v1}'' & P_{v2}'' & P_{v3}''\end{bmatrix}^T$ denote the two runway-threshold corner points expressed in the virtual frame. The positions of the points $P'$ and $P''$ in the virtual frame $F_v$ are the 3D deviations of the runway front corner points relative to the aircraft. These coordinates are unknown, and from Remark \ref{Remark_1}, $P_{v3}'=P_{v3}''$. Hence, the unknown vector can be defined as
\begin{equation*}    \boldsymbol{\mathcal{P}}_v=\begin{bmatrix}P_{v1}' & P_{v1}'' & P_{v2}' & P_{v2}'' & P_{v3}'\end{bmatrix}^T .
\end{equation*}
The available information is: (i) the velocity $\boldsymbol{b}_v$ and the acceleration $\dot{\boldsymbol{b}}_v$ of the aircraft in the virtual frame, obtained from the IMU/IRS, and (ii) the virtual measurement vector $\boldsymbol{y}_v$ obtained from the image. The orientation of the aircraft is assumed to be known precisely from the inertial sensors. The problem is to design an observer that estimates ${\boldsymbol{\mathcal{P}}}_v$ from the measurements $\boldsymbol{b}_v$, $\dot{\boldsymbol{b}}_v$ and $\boldsymbol{y}_v$, such that the estimation error converges to zero. Using the estimate $\hat{\boldsymbol{\mathcal{P}}}_v$, the position vector  $\boldsymbol{E}_v$ is reconstructed. Both corner points lie on the threshold line, so these points share the same along-track and vertical coordinates, and are symmetric about the runway centerline. The touchdown point lies at the known distance $D$ beyond the threshold line. Hence, the deviations and the unknown runway width $W$ follow from $\hat{\boldsymbol{\mathcal{P}}}_v$ as
\begin{align*}
    \hat{E}_{v3} &= \hat{P}_{v3}', \\
    \hat{E}_{v2} &= \tfrac{1}{2}\big(\hat{P}_{v2}' + \hat{P}_{v2}''\big), \\
    \hat{E}_{v1} &= \hat{P}_{v1}' + D, \\
    \hat{W} &= \big|\hat{P}_{v2}'' - \hat{P}_{v2}'\big| = 2\big|\hat{E}_{v2}-\hat{P}_{v2}'\big|.
\end{align*}

The problem of estimation of the deviations can be solved by defining an unmeasured variable $\eta$, which is the inverse of altitude, as
\begin{equation}
\label{eq:5}
\eta = \frac{1}{P_{v3}'}.
\end{equation} 
The problem defined by Eqs. \eqref{eq:1}-\eqref{eq:4} can be equivalently represented as the following system 
\begin{equation}
\label{eq:6}
\begin{aligned}
    \dot{y}_1' &= -(b_{v1} - b_{v3}y_1')\eta \\
    \dot{y}_2' &= -(b_{v2} - b_{v3}y_2')\eta\\
    \dot{y}_1'' &= -(b_{v1} - b_{v3}y_1'')\eta\\
    \dot{y}_2'' &= -(b_{v2} - b_{v3}y_2'')\eta\\
    \dot{\eta} &= b_{v3}\eta^2
\end{aligned} 
\end{equation}
where $\boldsymbol{y}_v = [y_1' \hspace{0.2cm} y_{2}' \hspace{0.2cm} y_{1}'' \hspace{0.2cm} y_{2}'']^T$ is the measurement vector and $\eta$ is the variable to be estimated. In summary, the system \eqref{eq:6} can be rewritten in a nonlinear system dynamics form as
\begin{align}
\label{eq:7a}
 \dot{\boldsymbol{y}}_v &= F(\boldsymbol{b}_v,\boldsymbol{y}_v)\eta,\\
 \label{eq:7b}
 \dot{\eta} &= b_{v3}\eta^2,
\end{align}
where $\boldsymbol{y}_v \in \mathbb R^4$ is the measured output, and $\boldsymbol{b}_v \in \mathbb R^3$ is the control input. The objective is to estimate $\eta$ using the known vectors $\boldsymbol{b}_v$ and $\boldsymbol{y}_v$. The system is observable if the following condition is satisfied \cite{gibert2015new}
\begin{equation}
\label{eq:8}
(b_{v1} - b_{v3}y_1')^2 + (b_{v2} - b_{v3}y_2')^2 + (b_{v1} - b_{v3}y_1'')^2 + (b_{v2} - b_{v3}y_2'')^2 > 0.
\end{equation}
It can be proved that the condition in Eq.~\eqref{eq:8} is always satisfied during the landing phase of an aircraft if the two feature points chosen are $\boldsymbol{P}'$ and $\boldsymbol{P}''$. This condition is derived from the observability matrix. In the virtual frame, $P_{v1}'=P_{v1}''$ (same along-track position), so $y_1'= y_1''$ from Eq. \eqref{eq:1}. The independent variables are therefore $y_1'$, $y_2'$, $y_2''$ and $\eta$, and the unknown vector is $\boldsymbol{\mu} = \begin{bmatrix}
    y_1' & y_2' & y_2'' & \eta
\end{bmatrix}^T$. To analyze the observability of Eqs.~\eqref{eq:1}-\eqref{eq:6}, consider the Jacobian 
\begin{equation*}
    \mathbf{J} = \begin{bmatrix}
       \left(\frac{\partial y_1'}{\partial \boldsymbol{\mu}}\right)^T\\
       \left(\frac{\partial y_2'}{\partial \boldsymbol{\mu}}\right)^T\\
       \left(\frac{\partial y_2''}{\partial \boldsymbol{\mu}}\right)^T\\
       \left(\frac{\partial \dot{y}_1'}{\partial \boldsymbol{\mu}}\right)^T\\
       \left(\frac{\partial \dot{y}_2'}{\partial \boldsymbol{\mu}}\right)^T\\
       \left(\frac{\partial \dot{y}_1''}{\partial \boldsymbol{\mu}}\right)^T\\
       \left(\frac{\partial \dot{y}_2''}{\partial \boldsymbol{\mu}}\right)^T\\
    \end{bmatrix}=\begin{bmatrix}
        1 & 0 & 0 & 0\\
        0 & 1 & 0 & 0\\
        0 & 0 & 1 & 0\\
        * & * & * & -(b_{v1}-b_{v3}y_1')\\
        * & * & * & -(b_{v2}-b_{v3}y_2')\\
        * & * & * & -(b_{v1}-b_{v3}y_1'')\\
        * & * & * & -(b_{v2}-b_{v3}y_2'')
        \end{bmatrix},
\end{equation*} 
where $*$ denotes the terms with no effect on the observability, since they are eliminated by the first three rows. The system is observable if the Jacobian $\mathbf{J}$ has full rank. It holds when at least one of the terms in the last column is non-zero.

\begin{proposition} \label{proposition:1}
The system in Eq.~\eqref{eq:6} with the measurement vector in Eq.~\eqref{eq:1} is observable if the rank of $\mathbf{J}$ is full, i.e., $\operatorname{rank}(\mathbf{J}) = 4$ , where $\mathbf{J} \in \mathbb{R}^{ 7\times4}$ \cite{krener1985nonlinear}. 
\end{proposition}

\begin{proposition}\label{proposition:2}
The system given by Eq. \eqref{eq:6} is observable, if the condition
\begin{equation*}
\left(\underbrace{b_{v1} - b_{v3}y_1'}_{g_1}\right)^2
+ \left(\underbrace{b_{v2} - b_{v3}y_2'}_{g_2}\right)^2
+ \left(\underbrace{b_{v1} - b_{v3}y_1''}_{g_3}\right)^2
+ \left(\underbrace{b_{v2} - b_{v3}y_2''}_{g_4}\right)^2 > 0
\end{equation*} is satisfied \cite{gibert2015new}.
\end{proposition}
The observability condition can be verified by considering the following two cases. First, when $b_{v3} \neq 0$, the terms $g_2$ and $g_4$ cannot simultaneously be zero. This follows from $y_2' \ne y_2''$, since the two corner points lie on distinct runway edges. Second, when $b_{v3}=0$, the aircraft is in a wings-level flight condition. The left-hand side of the condition in Proposition \ref{proposition:2} becomes $2b_{v1}^2 + 2b_{v2}^2$. However, during a fixed-wing aircraft landing, the forward velocity $b_{v1}$ is always non-zero. This proves that the observability condition is always satisfied during the landing operation.


From the estimate $\hat{\eta}$ of $\eta$ and using Eq. \eqref{eq:5}, the variable $\hat{P}_{v3}'$ can be calculated. Using $\hat{P}_{v3}'$, and $\boldsymbol{y}_v$ from Eq. \eqref{eq:1}, it follows that
\begin{align*}
    \hat{P}_{v1}' &= y_1'\hat{P}_{v3}', &\hat{P}_{v1}'' &= y_1''\hat{P}_{v3}'',
    &\hat{P}_{v2}' &= y_2'\hat{P}_{v3}', &\hat{P}_{v2}'' &= y_2''\hat{P}_{v3}''.
\end{align*}
The coordinates of the point $\boldsymbol{P}'$ in the camera frame $F_c$ can be computed using
\begin{equation*}
    \begin{bmatrix}\hat{P}_{c1}'\\
    \hat{P}_{c2}'\\
    \hat{P}_{c3}'
    \end{bmatrix}= {}^{v}\boldsymbol{R}_c^{-1}\begin{bmatrix}
        \hat{P}_{v1}'\\
         \hat{P}_{v2}'\\
          \hat{P}_{v3}'
        \end{bmatrix}.
\end{equation*}

\section{Observer-based Control Design and Stability Analysis}\label{sec:estimation_prob}
This section presents a reduced-order observer and state-feedback controller designs for the landing maneuver of the aircraft. The exponential convergence of the observer estimation error and the stability of the nominal tracking controller are established, followed by an analysis of the closed-loop stability of the interconnected observer–controller system.

\subsection{Reduced-Order Observer Design}

Selecting relevant feature points $\boldsymbol{P}'$ and $\boldsymbol{P}''$ on the runway threshold line as illustrated in Fig. \ref{fig:dev_not}, a measurement combination similar to \cite{gibert2018visual} is considered as follows
\begin{equation}
\label{eq:9}
    z_1 = b_{v1}y_1' - \frac{1}{2}b_{v3}y_1'^2 + b_{v2}y_2' - \frac{1}{2}b_{v3}y_2'^2 + b_{v1}y_1'' - \frac{1}{2}b_{v3}y_1''^2
    + b_{v2}y_2'' - \frac{1}{2}b_{v3}y_2''^2.
\end{equation}
Taking the time derivative of Eq.~\eqref{eq:9}, ${z}_1$ dynamics can be expressed as
\begin{equation}
\label{eq:10}
    \dot{z}_1 = \Delta_y\eta + \chi(\boldsymbol{y}_v,\dot{\boldsymbol{b}}_v),
\end{equation}
where
\begin{equation}
\label{eq:11}
\begin{aligned}
    \Delta_y &= (b_{v1} - b_{v3}y_1')^2 + (b_{v2} - b_{v3}y_2')^2 + (b_{v1} - b_{v3}y_1'')^2 + (b_{v2} - b_{v3}y_2'')^2, \\    \chi(\boldsymbol{y}_v,\dot{\boldsymbol{b}}_v) &= \dot{b}_{v1}y_1' - \frac{1}{2}\dot{b}_{v3}y_1'^2 + \dot{b}_{v2}y_2' - \frac{1}{2}\dot{b}_{v3}y_2'^2 + \dot{b}_{v1}y_1''
    -\frac{1}{2}\dot{b}_{v3}y_1''^2 + \dot{b}_{v2}y_2'' - \frac{1}{2}\dot{b}_{v3}y_2''^2.
\end{aligned}
\end{equation}
Using Eqs.~\eqref{eq:10} and \eqref{eq:7b}, the nonlinear system dynamics for the estimation problem can be redefined as
\begin{equation}
\label{eq:12}
\begin{aligned}
    \dot{z}_1 &= \Delta_y\eta + \chi(\boldsymbol{y}_v,\dot{\boldsymbol{b}}_v)\\
    \dot{\eta} &= b_{v3}\eta^2.
\end{aligned}
\end{equation}
In the system in Eq. \eqref{eq:12}, $z_1$ is a measured variable, whereas $\eta$ is an unmeasured variable. The term $\chi(\boldsymbol{y}_v,\dot{\boldsymbol{b}}_v)$ consists of known variables, namely the virtual measurement vector $\boldsymbol{y}_v$ and the aircraft acceleration $\dot{\boldsymbol{b}}_v$. Since $\Delta_y > 0$ is always satisfied during the landing maneuver (refer to the proof of Proposition \ref{proposition:2}), the unmeasured variable $\eta$ can be uniquely reconstructed from the variable ${z}_1$, its time derivative, and the known terms in Eq. \eqref{eq:12}. Therefore, the system is said to be observable.

The term $\chi(\boldsymbol{y}_v,\dot{\boldsymbol{b}}_v)$ can be neglected in the observer design pertaining to the input-output injection \cite{plestan1997linearization}. By applying a state-coordinate transformation, define 
$\boldsymbol{\Psi}=\begin{bmatrix}
        z_1 \\
        \dot{z}_1
    \end{bmatrix}=\begin{bmatrix}
        z_1\\
        \Delta_y \eta
    \end{bmatrix}$, where $\Delta_y$ from \eqref{eq:11} can be rewritten as $\Delta_y = 2b_{v1}^2 + 2b_{v2}^2-2b_{v3}z_1$, one gets
    \begin{equation*}
        \boldsymbol{\Psi} = \begin{bmatrix}
            z_1\\
            (2b_{v1}^2 + 2b_{v2}^2 - 2b_{v3}z_1)\eta
        \end{bmatrix}.
    \end{equation*} Then, neglecting the term $\chi(\boldsymbol{y}_v,\dot{\boldsymbol{b}}_v)$ and defining a new state vector $\boldsymbol{\xi} = [z_1 \hspace{0.2cm} \dot{z}_1]^T = [\xi_1 \hspace{0.2cm}\xi_2]^T$, the system can be represented as follows
\begin{equation}
\label{eq:13}
    \dot{\boldsymbol{\xi}} = \underbrace{\begin{bmatrix}
        0 & 1\\
        0 & 0
    \end{bmatrix}}_{\boldsymbol{A}}\boldsymbol{\xi} + \underbrace{\begin{bmatrix}
        0\\
        \Phi_2(\eta,\boldsymbol{b}_v,\dot{\boldsymbol{b}}_v,\boldsymbol{y}_v)
    \end{bmatrix}}_{\boldsymbol{\Phi}(\eta,\boldsymbol{b}_v,\dot{\boldsymbol{b}}_v,\boldsymbol{y}_v)}.
\end{equation}
The matrix $\boldsymbol{\Phi(.)}$ consists of a nominal part, $\boldsymbol{\Phi}_N$, and an unknown part, $\Delta\boldsymbol{\Phi}$, such that
\begin{equation}
\label{eq:14}
    \boldsymbol{\Phi(.)} = \boldsymbol{\Phi}_N + \Delta\boldsymbol{\Phi}.
\end{equation} The observer for the system described in Eq.~\eqref{eq:13} can be given as
\begin{equation}
\label{eq:15}
   \dot{\hat{{\boldsymbol{\xi}}}} = \boldsymbol{A}\hat{\boldsymbol\xi} + \boldsymbol{\Phi}_N(\hat{\eta},\boldsymbol{b}_v,\dot{\boldsymbol{b}}_v,\boldsymbol{y}_v) + \boldsymbol{\kappa}(\xi_1,\hat{\xi}_1), 
\end{equation} 
where $\hat{\boldsymbol\xi}$ is the estimate of $\boldsymbol\xi$, and the function $\kappa(\xi_1,\hat{\xi}_1)$ is the correction term that forces $\hat{\boldsymbol\xi}$ to converge to the actual value $\boldsymbol\xi$. The correction term depends only on the measured variable $\xi_1$ and estimated state $\hat{\xi}_1$. 
Let us define the estimation error as 
\begin{equation*}
\boldsymbol{e} = \hat{\boldsymbol{\xi}} - \boldsymbol{\xi}.
\end{equation*}
The estimation error dynamics can be expressed as
\begin{equation}
\label{eq:16}
    \dot{\boldsymbol{e}} = \boldsymbol{A}\boldsymbol{e} + \boldsymbol{\Phi}_N(\hat\eta,\boldsymbol{b}_v,\dot{\boldsymbol{b}}_v,\boldsymbol{y}_v) - \boldsymbol{\Phi}(\eta,\boldsymbol{b}_v,\dot{\boldsymbol{b}}_v,\boldsymbol{y}_v) + \boldsymbol{\kappa}(\xi_1,\hat{\xi}_1).
\end{equation}
The role of $\boldsymbol{\kappa}(\xi_1,\hat{\xi}_1)$ is to enforce observer convergence in the presence of error in the initial condition $\boldsymbol{e}(0)$ and uncertainty $\Delta\boldsymbol{\Phi}$. For the proof of the high-gain observer, Theorem 4.1 from \cite{bernard2019observer} is followed. From the transformation of state coordinates, it is known that $\hat{\boldsymbol\xi} = \boldsymbol{\Psi}(\hat{\boldsymbol{z}})$, where $\hat{\boldsymbol{z}} = \begin{bmatrix}\hat{z}_1 & \hat{\eta}
\end{bmatrix}^T$. The time derivative of $\hat{\boldsymbol\xi}$ is given by
\begin{equation}
\label{eq:17}
    \dot{\hat{\boldsymbol{\xi}}} = \frac{\partial\boldsymbol{\Psi}}{\partial\hat{\boldsymbol{z}}}\dot{\hat{\boldsymbol{z}}}\to \dot{\hat{\boldsymbol{z}}}=\left[\frac{\partial\boldsymbol{\Psi}}{\partial\hat{\boldsymbol{z}}}\right]^{-1}\dot{\hat{\boldsymbol{\xi}}},
\end{equation} 
where $\frac{\partial\boldsymbol{\Psi}}{\partial \boldsymbol{\hat{z}}} = \begin{bmatrix}
    1 & 0\\
    -2b_{v3}\hat{\eta} & \Delta_y
\end{bmatrix}$. The term $\Delta_y$, defined in Eq. \eqref{eq:11}, corresponds to the observability condition established in Proposition \ref{proposition:2}. It has been proved above that $\Delta_y > 0$ is satisfied throughout the landing maneuver of the aircraft; this implies $\operatorname{det}\left[\frac{\partial\boldsymbol{\Psi}}{\partial\hat{\boldsymbol{z}}}\right] \neq 0$. Using the input-output injection \cite{plestan1997linearization}, the observer dynamics for the complete system in Eq.~\eqref{eq:12} can be represented by
\begin{equation}
\label{eq:18}
    \begin{bmatrix}
        \dot{\hat{z}}_1\\
        \dot{\hat{\eta}}
    \end{bmatrix}= \begin{bmatrix}
        \Delta_y\hat{\eta} + \chi(\boldsymbol{y}_v,\dot{\boldsymbol{b}}_v)\\
        b_{v3}\hat{\eta}^2
    \end{bmatrix}+\left[\frac{\partial\boldsymbol{\Psi}}{\partial\hat{\boldsymbol{z}}}\right]^{-1}\boldsymbol{\kappa}(z_1,\hat{z}_1).
\end{equation} 
%
From the estimate $\hat{\eta}$ provided by the observer in Eq.~\eqref{eq:18} and the virtual measurement vector $\boldsymbol{y}_v$, the estimates $\hat{E}_{v1}$, $\hat{E}_{v2}$ and $\hat{E}_{v3}$ are computed in two steps. First, the estimate $\hat{\boldsymbol{\mathcal{P}}}_v$ is obtained using Eqs.~\eqref{eq:1} and~\eqref{eq:5}. Then, $\hat{\boldsymbol{E}}_v$ follows from $\hat{\boldsymbol{\mathcal{P}}}_v$ through the relations given in Section~\ref{sec:Prob_formulation}. The calculation of the correction term $\boldsymbol{\kappa}(z_1,\hat{z}_1)$ is detailed in the next subsection.

\subsubsection{Observer Gain Design}
\begin{figure}[htbp]
    \centering    \includegraphics[width=0.6\linewidth]{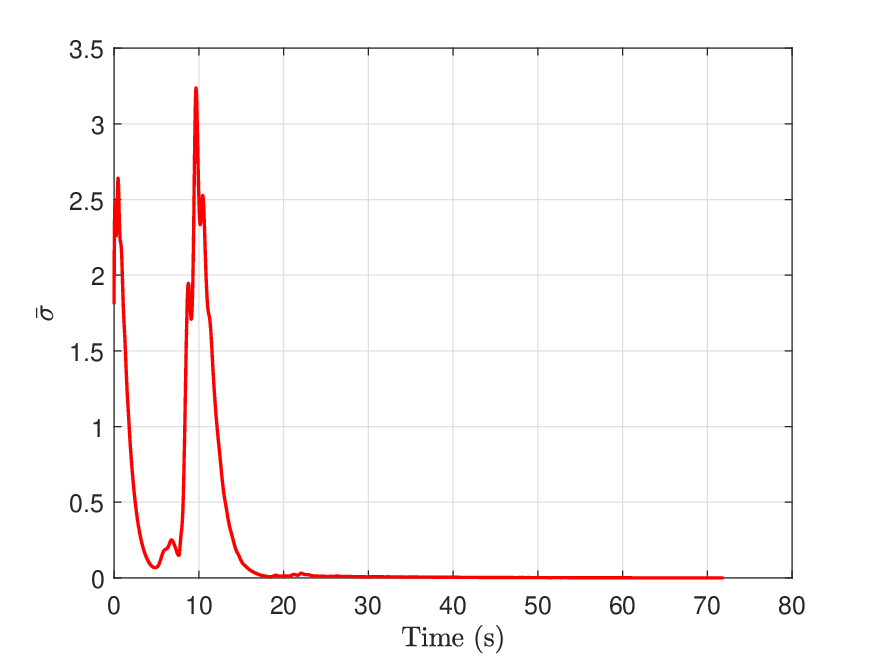}
    \caption{Evolution of the dynamic saturation bound for the high-gain observer.}
    \label{fig:saturation_bound}
\end{figure}

The reduced-order observer designed for the system has a correction term that is computed by
\begin{equation}
\label{eq:19}
    \boldsymbol{\kappa}(z_1,\hat{z}_1) = \boldsymbol{\Lambda}^{-1}\boldsymbol{K} sat_{\bar{\sigma}}(z_1-\hat{z}_1),
\end{equation} 
where the gain $\boldsymbol{K}$ is defined as
\begin{equation}
\label{eq:20}
    \boldsymbol{K} = \begin{bmatrix}
        K_1\\
        K_2
    \end{bmatrix} 
\end{equation} 
such that the matrix $(\boldsymbol{A-KC})$ is hurwitz, and $\boldsymbol{C}=\begin{bmatrix}
    1 & 0
\end{bmatrix}$. The diagonal scaling matrix $\boldsymbol{\Lambda}$ is chosen as
\begin{equation}
\label{eq:21}
    \boldsymbol{\Lambda} = \begin{bmatrix}
        \tau & 0\\
        0 & \tau^2
    \end{bmatrix},
\end{equation} 
where \(\tau>0\) is a tuning parameter that determines the scaling of the observer correction gain. The saturation function $sat_{\bar{\sigma}}(z_1-\hat{z}_1)$ is applied to ensure bounded estimated state in the transient phase, as the high-gain observer may exhibit a peaking phenomenon \cite{astolfi2018low, zareian2021modification}, and is selected as
\begin{equation}
\label{eq:22}
    sat_{\bar{\sigma}}(z_1-\hat{z}_1) = max\{-\bar{\sigma}, min\{\bar{\sigma},z_1-\hat{z}_1\}\},
\end{equation} 
where $\bar{\sigma} = \sqrt{\sigma}$. $\sigma$ is dynamically updated based on the estimation error using
\begin{equation}
\label{eq:23}
    \dot{\sigma} = -l\lambda_{\sigma}\sigma + l(\lambda_\sigma + \epsilon)(z_1 - \hat{z}_1)^2, \hspace{0.2cm}\sigma(0)\geq0
\end{equation} 
where $l$ is a high-gain parameter, $\lambda_\sigma>0$, and $\epsilon>0$ are parameters from \cite{astolfi2017stubborn}. In the transient phase, when $(z_1-\hat{z}_1)$ is large, the second term dominates. Hence, $\sigma$ along with $\bar{\sigma}$ grows. Once $\bar\sigma$ exceeds the estimation error, $sat_{\bar{\sigma}}(z_1-\hat{z}_1)=(z_1-\hat{z}_1)$, it behaves like a standard high-gain observer. When the estimation error goes to zero, the first term dominates, i.e., $\dot{\sigma} = -l\lambda_{\sigma}\sigma$ indicates exponential decay, so $\bar{\sigma}$ shrinks as illustrated in Fig. \ref{fig:saturation_bound}.

\subsubsection{Filtering of the Estimated Lateral Deviation}
Due to high-frequency noise in the lateral deviation estimate arising from image-based measurements, a first-order discrete-time low-pass filter is used prior to control allocation. The filtered estimate $\hat{E}_{v2}^f$ is shown in Fig. \ref{fig:deviation_estimates} and is computed by
\begin{equation}
\label{eq:24}
    \hat{E}_{v2}^f(k) = \hat{E}_{v2}^{f}(k-1) + \alpha_f(\hat{E}_{v2}(k) - \hat{E}_{v2}^{f}(k-1)).
\end{equation}
The filter gain $\alpha_f \in (0,1)$ is related to the filter time constant $\tau_{lat}$ as $\alpha_f = T_s/(\tau_{lat}+ T_s)$, where $T_s$ is the sampling time. The time constant $\tau_{lat}$ is chosen to manage the trade-off between noise attenuation and lateral tracking performance. 


\subsection{Control Design}\label{sec:control}
This subsection describes the control design for the nonlinear research civil aircraft model (RCAM). The aircraft dynamics are modelled following the formulation in \cite{GARTEUR1995RCAM}. The aircraft is linearized about a trim condition (steady-state level flight) to design the longitudinal and lateral control. The lateral control uses a proportional-integral-derivative (PID) controller to align the aircraft with the runway, whereas the longitudinal control uses a linear quadratic integral (LQI) controller.

\subsubsection{Longitudinal Control}
The longitudinal control drives the aircraft to follow a glideslope reference trajectory. The following states are used as feedback for the longitudinal control problem: $u$, $w$, $\theta$, $q$, representing the velocity along the $x$-direction, velocity along the $z$-direction, the pitch angle, and the pitch rate, respectively. The gain matrix $\boldsymbol{K}_{\text{lqi}} \in \mathbb{R}^{2\times5}$ is designed to regulate the aircraft states to achieve tracking of the desired glideslope reference trajectory. The longitudinal control input $\boldsymbol{u}_{\text{long}} \in \mathbb{R}^{2}$ is given by 
\begin{equation}
\label{eq:25}
 \boldsymbol{u}_{\text{long}} =\begin{bmatrix}
    \delta_e\\
    \delta_{th}
 \end{bmatrix}= -\boldsymbol{K}_{\text{lqi}}\boldsymbol{x}_{\text{long}_{\text{aug}}},   
\end{equation} 
where the augmented longitudinal state vector $\boldsymbol{x}_{\text{long}_{\text{aug}}} \in \mathbb{R}^{5}$ comprises the longitudinal aircraft states with an additional integral state introduced to achieve glideslope reference tracking. The integral state is defined as \begin{align*}
    \int \left[
\frac{3}{V}\left(z-x\tan 3^\circ+0.1\int(z-x\tan 3^\circ)dt\right)-\gamma
\right]dt,
\end{align*} 
where $(z-x\tan 3^\circ)$ represents the deviation from the desired $(3^\circ)$ glideslope, $V$ is the aircraft speed, and $\gamma$ denotes the flight-path angle. $(x,y,z)$ is the aircraft position in the inertial frame of reference. 
The gain $\boldsymbol{K}_{\text{lqi}}$ of the LQI controller maps the augmented state to the control commands, namely the elevator deflection $\delta_e$ and the throttle input $\delta_{th}$. The desired flight path angle $\gamma_d$ is determined by the altitude tracking error, while considering the small-angle assumption, as follows
\begin{align*}
    \gamma_d=\arcsin\left(\frac{z-z_d}{V\tau_z}\right)
\approx \frac{z-z_d}{V\tau_z},
\end{align*} where $z_d$ is the desired altitude, $z$ is the current altitude, $V$ is the airspeed, and $\tau_z$ is a positive time constant. The LQI controller is designed by appropriately selecting the state and control weighting matrices, $\boldsymbol{Q}_{\text{lqi}}$ and $\boldsymbol{R}_{\text{lqi}}$, to achieve desired tracking performance and control effort.


\subsubsection{Lateral Control}
The objective of the lateral directional control is to align the aircraft with the runway centerline during the approach phase of the landing. 
The lateral control is divided into two parts: the first generates the aileron deflection $\delta_a$, and the second generates the rudder deflection $\delta_r$. The desired heading is calculated using the runway heading and lateral correction and is given as $\psi_d = \psi_{\text{runway}} + \Delta \psi$, where the heading correction depends on the lateral velocity $\dot{y}$ and is computed by $\Delta\psi= \dot{y}/V$. The commanded heading rate is obtained from the heading tracking error as $\dot{\psi}_{\text{cmd}} = (\psi_d -\psi)/ \tau_\psi$, where $\psi$ is the actual heading and $\tau_\psi$ is a time constant. The desired roll angle is computed by using the commanded heading rate under the coordinated turn assumption and is given as $\phi_d = \arctan(V\dot{\psi}_{\text{cmd}}/g) \approx V\dot{\psi}_{\text{cmd}}/g$. A PID based roll-angle controller generates the aileron deflection $\delta_a$, while the rudder deflection $\delta_r$ is obtained by feeding the yaw rate $r$ through a washout filter. The aileron and rudder control surface deflections are computed as
\begin{equation*}
\begin{aligned}
    \delta_a &= K_p (\phi_d - \phi) + K_d \frac{d\phi}{dt} + K_I \int(\phi_d - \phi),\\
    \delta_r &=- 0.5 \left( \frac{10s}{10s + 1} \right) r,
    \end{aligned}
\end{equation*}
where $K_p$, $K_I$ and $K_d$ are the tunable proportional, integral and derivative gains, respectively. The lateral control input vector $\boldsymbol{u}_{lat}$ is defined as
\begin{equation*}
\label{eq:28}
    \boldsymbol{u}_{lat} = \begin{bmatrix}
        \delta_a\\
        \delta_r
    \end{bmatrix}.
\end{equation*} 
 During the approach phase, the aircraft may experience transient yawing motions due to lateral corrections and coupled lateral-directional dynamics. The washout-filtered yaw-rate feedback provides damping of these transient motions while attenuating low-frequency yaw-rate components. This prevents the rudder from unnecessarily opposing sustained turning maneuvers and is particularly useful when the rudder is employed primarily for yaw damping rather than as the principal means of lateral trajectory correction.

\subsection{Convergence Analysis of the Reduced-Order Observer}\label{sec:convergence}
The following analysis establishes the exponential convergence of the observer estimation error to zero.  
The error dynamics of the reduced-order high gain observer from Eqs. \eqref{eq:16} and \eqref{eq:19} can be rewritten as 
\begin{equation}
\label{eq:29}
    \dot{\boldsymbol{e}} = \boldsymbol{A}\boldsymbol{e} + \boldsymbol{\Phi}_N(\hat{\eta},\boldsymbol{b}_v,\dot{\boldsymbol{b}}_v,\boldsymbol{y}_v) - \boldsymbol{\Phi}(\eta,\boldsymbol{b}_v,\dot{\boldsymbol{b}}_v,\boldsymbol{y}_v) + \boldsymbol{\Lambda}^{-1}\boldsymbol{K}(z_1 - \hat{z}_1).
\end{equation}
This can be further simplified as 
\begin{equation}\label{eq:30}
    \dot{\boldsymbol{e}} = (\boldsymbol{A-\Lambda^{-1}KC})\boldsymbol{e} + \boldsymbol{\Phi}_N(\hat{\eta},\boldsymbol{b}_v,\dot{\boldsymbol{b}}_v,\boldsymbol{y}_v) - \boldsymbol{\Phi}(\eta,\boldsymbol{b}_v,\dot{\boldsymbol{b}}_v,\boldsymbol{y}_v),
\end{equation} 
where $\boldsymbol{A -\Lambda^{-1}KC} = \begin{bmatrix}
    -K_1/\tau & 1\\
    -K_2/\tau^2 & 0
\end{bmatrix}$. The dynamics of the observer estimation error can be simplified as
\begin{align*}
    \dot{e}_1 &= -\frac{K_1}{\tau}e_1 + e_2,\\
    \dot{e}_2 &= -\frac{K_2}{\tau^2}e_1 + \Phi_{N,2}(\hat{\eta},.)-\Phi_2(\eta,.).
\end{align*} 
Defining the scaled error coordinates as $\boldsymbol{\rho} = \boldsymbol{D}\boldsymbol{e}$ and $\boldsymbol{D} = \begin{bmatrix}
    1 & 0\\
    0 & \tau
\end{bmatrix}$, i.e., $\rho_1 = e_1$ and $\rho_2=\tau e_2$, the dynamics of the scaled error coordinates, by substituting the above equations, result in
\begin{align*}
    \dot{\rho}_1 &= \frac{1}{\tau}(\rho_2-K_1\rho_1)\\
    \dot{\rho}_2 &= -\frac{K_2}{\tau}\rho_1 + \tau[\Phi_{N,2}(\hat{\eta},.)-\Phi_2(\eta,.)].
\end{align*} Rewriting it in matrix form gives
\begin{align*}
    \dot{\boldsymbol{\rho}} = \frac{1}{\tau}\begin{bmatrix}
        -K_1 & 1\\
        -K_2 & 0
    \end{bmatrix}\boldsymbol{\rho} +\begin{bmatrix}
        0\\
        \tau[\Phi_{N,2}(\hat{\eta},.)-\Phi_2(\eta,.)]
    \end{bmatrix}.
\end{align*} Let $\delta = \tau[\Phi_{N,2}(\hat{\eta},.)-\Phi_2(\eta,.)]$, the above equation can be given as
\begin{equation*}
    \dot{\boldsymbol{\rho}} = \frac{1}{\tau}(\boldsymbol{A}-\boldsymbol{KC})\rho + \boldsymbol{B}\delta,
\end{equation*} 
where $\boldsymbol{B}=\begin{bmatrix}
    0 & 1
\end{bmatrix}^T$. From the Lipschitz condition, $\|\Phi_N - \Phi\| \leq L_{\Phi}\|\hat{\eta}-\eta\|$ and $\|\hat{\eta}-\eta\|^2 \leq c_{\eta}\|\boldsymbol{e}\|^2$ can be expressed, where $L_{\Phi}$ and $c_{\eta}$ are the Lipschitz constants. Using these inequalities and the fact $\|\boldsymbol{e}\| \leq \|\boldsymbol{\rho}\|/\tau$ for $\tau \in (0,1]$, the following can be written
\begin{equation*}
    \delta^2 = \tau^2\|\Phi_{N,2}(\hat{\eta},.)-\Phi_2(\eta,.)\|^2 \leq \tau^2L_{\Phi}^2c_{\eta}\|\boldsymbol{e}\|^2 \leq L_{\Phi}^2c_{\eta}\|\boldsymbol{\rho}\|^2.
\end{equation*}
Consider a positive definite Lyapunov function candidate $V_e$ as 
\begin{equation}\label{eq:31}
    V_e = \boldsymbol{\rho}^T\boldsymbol{P}\boldsymbol{\rho}, \quad \boldsymbol{P}>0.
\end{equation}
$\boldsymbol{P}$ is obtained by solving $(\boldsymbol{A}-\boldsymbol{KC})^T\boldsymbol{P} + \boldsymbol{P}(\boldsymbol{A}-\boldsymbol{KC})=-\boldsymbol{Q}$, where $\boldsymbol{Q} =  \boldsymbol{Q}^T > 0$. Differentiating Eq. \eqref{eq:31} with respect to time and substituting for $\dot{\boldsymbol{\rho}}$ give
\begin{equation}\label{eq:32}
\dot{V}_e = -\frac{1}{\tau}\boldsymbol{\rho}^T\boldsymbol{Q}\boldsymbol{\rho} + 2 \boldsymbol{\rho}^T\boldsymbol{PB}\delta.
\end{equation}
%
By the bounds on $V_e$, which are $\alpha_1 = \lambda_{min}(\boldsymbol{P})$ and $\alpha_2 =\lambda_{max}(\boldsymbol{P})$, $\alpha_1\|\boldsymbol{\rho}\|^2 \leq V_e \leq \alpha_2 \|\boldsymbol{\rho}\|^2$ is expressed. Also, since $\boldsymbol{Q} = \boldsymbol{Q}^T >0$, its eigen values are real and positive, the bound $\boldsymbol{\rho}^T\boldsymbol{Q}\boldsymbol{\rho} \geq \lambda_{min}(\boldsymbol{Q}) \|\boldsymbol{\rho}\|^2$ holds. Using this relation, Eq.~\eqref{eq:32} can be written as
\begin{equation}\label{eq:32b}
 \dot{V}_e \leq -\frac{\lambda_{min}(\boldsymbol{Q})}{\tau}\|\boldsymbol{\rho}\|^2 + 2\boldsymbol{\rho}^T\boldsymbol{PB}\delta.   
\end{equation} 
Bounding the second term using the Cauchy-Schwarz and Young's inequalities with $\epsilon_1 = \lambda_{min}(\boldsymbol{Q})/2\tau$ and $\|\boldsymbol{B}\|=1$ results in
\begin{equation*}    2\boldsymbol{\rho}^T\boldsymbol{PB}\delta \leq \frac{\lambda_{min}(\boldsymbol{Q})}{2\tau}\|\boldsymbol{\rho}\|^2 + \frac{2\tau}{\lambda_{min}(\boldsymbol{Q})}\|\boldsymbol{P}\|^2\delta^2,
\end{equation*} for $\tau \in (0,1]$, $\|\boldsymbol{e}\| \leq \|\boldsymbol{\rho}\|/\tau$, because $e_1 = \rho_1$ and $e_2 = \rho_2/\tau$. Using the above inequality and the bound on the term $\delta^2$, Eq.~\eqref{eq:32b} can be represented as
\begin{equation}\label{eq:35}
    \dot{V}_e \leq -\left(\frac{\lambda_{min}(\boldsymbol{Q})}{2\tau}-r\tau L_{\Phi}^2c_{\eta}\right)\|\boldsymbol{\rho}\|^2,
\end{equation} 
where $r = 2\|\boldsymbol{P}\|^2/\lambda_{min}(\boldsymbol{Q})$. Considering
\begin{equation*}
    \lambda_1 = \left(\lambda_{min}(\boldsymbol{Q})/2\tau\right)-r\tau L_{\Phi}^2c_{\eta},
\end{equation*}
the above equation can be rewritten as
\begin{equation}\label{eq:36b}
    \dot{V}_e \leq -\lambda_1 \|\boldsymbol{\rho}\|^2.
\end{equation} 
For $\lambda_1>0$, the condition $\lambda_{min}(\boldsymbol{Q})/2\tau > r\tau L_{\Phi}^2c_{\eta}$ must be satisfied. The condition obtained by multiplying this inequality by $2\tau\lambda_{min}(\boldsymbol{Q})$ on both sides and solving for $\tau$ results in
\begin{equation}\label{eq:37}
    \tau < \tau* = \text{min}\left\{1, \frac{\lambda_{min}(\boldsymbol{Q})}{2\lambda_{max}(\boldsymbol{P})L_{\phi}\sqrt{c}_{\eta}}\right\}.
\end{equation} The terms $\boldsymbol{P, Q}$, $L_{\Phi}, c_{\eta}$ do not depend on $\tau$. By choosing $\tau$ sufficiently small, the condition holds true.


Since $V_e \leq \alpha_2 \|\boldsymbol{\rho}\|^2$, the derivative of the Lyapunov function $V_e$ from Eq.~\eqref{eq:36b} can be expressed as
\begin{equation}
    \dot{V}_e \leq -\frac{\lambda_1}{\alpha_2}V_e.
\end{equation}
Integrating the above equation with respect to time leads to
\begin{equation}\label{eq:41}
    V_e(t) \leq V_e(t_0)\exp\left[-\frac{\lambda_1}{\alpha_2} (t-t_0)\right].
\end{equation}
Combining $\alpha_1\|\boldsymbol{\rho}(t)\|^2 \leq V_e(t)$ with $V_e(t_0) \leq \alpha_2\|\boldsymbol{\rho}(t_0)\|^2$ yields
\begin{equation}\label{eq:42}
    \|\boldsymbol{\rho}(t)\| \leq \sqrt{\frac{\alpha_2}{\alpha_1}} \, \|\boldsymbol{\rho}(t_0)\| \, \exp\Big[-\frac{\lambda_1}{2\alpha_2}(t-t_0)\Big].
\end{equation} 
Using the relations $\|\boldsymbol{e}\| \leq \|\boldsymbol{\rho}\|/\tau$ and $\|\boldsymbol{\rho}(t_0)\| \leq \|\boldsymbol{e}(t_0)\|$, the following bound can be obtained as 
\begin{equation}
    \|\boldsymbol{e}(t)\| \leq \frac{1}{\tau}\sqrt{\frac{\alpha_2}{\alpha_1}}\|\boldsymbol{e}(t_0)\| \exp\Big[-\frac{\lambda_1}{2\alpha_2}(t-t_0)\Big].
\end{equation}
This proves the exponential convergence of the reduced-order observer estimation error to zero.

\subsection{Nominal Tracking Stability}\label{sec:nominal}
Assuming that the control inputs ensure tracking of the reference glideslope trajectory through the lateral and longitudinal control strategies described in Section~\ref{sec:control}, the resulting nominal closed-loop system can be expressed as
    \begin{equation}
    \label{eq:43}
        \dot{\boldsymbol{\zeta}}= \boldsymbol{A}_{CL}\boldsymbol{\zeta}.
    \end{equation} 
The closed-loop Jacobian matrix is partitioned as
\begin{equation*}
    \boldsymbol{A}_{CL}(t) =
    \begin{bmatrix}
        \boldsymbol{A}_{ll}(t) & \boldsymbol{A}_{lc}(t)\\
        \boldsymbol{A}_{cl}(t) & \boldsymbol{A}_{cc}(t)
    \end{bmatrix},
\end{equation*}
and the closed-loop state vector of the combined lateral and longitudinal tracking errors is defined as
\begin{equation*}
    \boldsymbol{\zeta} =
    \begin{bmatrix}
        \boldsymbol{\zeta}_{lat}\\
        \boldsymbol{\zeta}_{long}
    \end{bmatrix},
\end{equation*}
where $\boldsymbol{\zeta}_{lat}$ and $\boldsymbol{\zeta}_{long}$ denote the lateral and longitudinal state vectors, respectively. The diagonal blocks $\boldsymbol{A}_{ll}(t)$ and $\boldsymbol{A}_{cc}(t)$ represent the lateral and longitudinal closed-loop Jacobian matrices, respectively. The off-diagonal blocks $\boldsymbol{A}_{lc}(t)$ and $\boldsymbol{A}_{cl}(t)$ describe the coupling between the longitudinal and lateral dynamics. Let the positive definite Lyapunov function candidates for the lateral and longitudinal error dynamics be considered as
    \begin{align}
    \label{eq:44}
        V_{lat} &= \boldsymbol{\zeta}_{lat}^T\boldsymbol{P}_{lat}\boldsymbol{\zeta}_{lat}, \\ 
    \label{eq:45}
        V_{long} &= \boldsymbol{\zeta}_{long}^T\boldsymbol{P}_{long}\boldsymbol{\zeta}_{long},
    \end{align} 
where $\boldsymbol{P}_{lat} = \boldsymbol{P}_{lat}^T >0$ and $\boldsymbol{P}_{long} = \boldsymbol{P}_{long}^T> 0$. Differentiating of $V_{lat}$ results in
\begin{equation}
\label{eq:46}
\begin{aligned}
\dot{V}_{lat} &= \dot{\boldsymbol{\zeta}}_{lat}^T\boldsymbol{P}_{lat}\boldsymbol{\zeta}_{lat} + \boldsymbol{\zeta}_{lat}^T\boldsymbol{P}_{lat}\dot{\boldsymbol{\zeta}}_{lat}\\
     &= \boldsymbol{\zeta}_{lat}^T(\boldsymbol{A}_{ll}^T\boldsymbol{P}_{lat} + \boldsymbol{P}_{lat}\boldsymbol{A}_{ll})\boldsymbol{\zeta}_{lat} + \boldsymbol{\zeta}_{long}^T\boldsymbol{A}_{lc}^T\boldsymbol{P}_{lat}\boldsymbol{\zeta}_{lat} 
    + \boldsymbol{\zeta}_{lat}^T\boldsymbol{P}_{lat}\boldsymbol{A}_{lc}\boldsymbol{\zeta}_{long}.
\end{aligned}
\end{equation}
Since $\boldsymbol{\zeta}_{long}^T\boldsymbol{A}_{lc}^T\boldsymbol{P}_{lat}\boldsymbol{\zeta}_{lat} = (\boldsymbol{\zeta}_{lat}^T\boldsymbol{P}_{lat}\boldsymbol{A}_{lc}\boldsymbol{\zeta}_{long})^T = \boldsymbol{\zeta}_{lat}^T\boldsymbol{P}_{lat}\boldsymbol{A}_{lc}\boldsymbol{\zeta}_{long}$, the above equation can be rewritten as
\begin{equation}
\label{eq:47}
        \dot{V}_{lat} = \boldsymbol{\zeta}_{lat}^T(\boldsymbol{A}_{ll}^T\boldsymbol{P}_{lat} + \boldsymbol{P}_{lat}\boldsymbol{A}_{ll})\boldsymbol{\zeta}_{lat} + 2\boldsymbol{\zeta}_{lat}^T\boldsymbol{P}_{lat}\boldsymbol{A}_{lc}\boldsymbol{\zeta}_{long}.
\end{equation} 
Using the following inequality
\[\begin{split}
|x^T M y| \leq \| M \| \| x \| \| y \|,
\end{split}\]
and considering $x=\boldsymbol{\zeta}_{lat}$, $M =\boldsymbol{P}_{lat}\boldsymbol{A}_{lc}$, $y=\boldsymbol{\zeta}_{long}$, 
the second term in Eq. \eqref{eq:47} is expanded as 
\begin{equation}
\label{eq:48}
2\boldsymbol{\zeta}_{lat}^T\boldsymbol{P}_{lat}\boldsymbol{A}_{lc}\boldsymbol{\zeta}_{long} \leq 2\|\boldsymbol{P}_{lat}\|\|\boldsymbol{A}_{lc}\|\|\boldsymbol{\zeta}_{lat}\|\|\boldsymbol{\zeta}_{long}\|.
\end{equation}
From the first term in Eq.~\eqref{eq:47}, consider the Lyapunov equation $\boldsymbol{A}_{ll}^{T}\boldsymbol{P}_{lat} + \boldsymbol{P}_{lat}\boldsymbol{A}_{ll} = -\boldsymbol{Q}_{lat}$, where $\boldsymbol{Q}_{lat}>0$. It follows that
\begin{equation}
\label{eq:49}
\begin{aligned}
\boldsymbol{\zeta}_{lat}^{T}
\left(
\boldsymbol{A}_{ll}^{T}\boldsymbol{P}_{lat}
+\boldsymbol{P}_{lat}\boldsymbol{A}_{ll}
\right)
\boldsymbol{\zeta}_{lat}
&=
-\boldsymbol{\zeta}_{lat}^{T}
\boldsymbol{Q}_{lat}\boldsymbol{\zeta}_{lat}\\
&\leq
-\lambda_{\min}(\boldsymbol{Q}_{lat})
\|\boldsymbol{\zeta}_{lat}\|^{2}.
\end{aligned}
\end{equation}
Substituting Eqs. \eqref{eq:48} and \eqref{eq:49} into Eq. \eqref{eq:47} gives
\begin{equation}
\label{eq:50}
    \dot{V}_{lat} \leq -\lambda_{\min}(\boldsymbol{Q}_{lat})\|\boldsymbol{\zeta}_{lat}\|^2 + c_1\|\boldsymbol{\zeta}_{lat}\|\|\boldsymbol{\zeta}_{long}\|,
\end{equation} where $c_1 = 2\|\boldsymbol{P}_{lat}\|\|\boldsymbol{A}_{lc}\|$. 

Using a similar approach, the following relation using Eq. \eqref{eq:45} is obtained as
\begin{equation}
\label{eq:51}
    \dot{V}_{long} \leq -\lambda_{\min}(\boldsymbol{Q}_{long})\|\boldsymbol{\zeta}_{long}\|^2 + c_2\|\boldsymbol{\zeta}_{long}\|\|\boldsymbol{\zeta}_{lat}\|,
\end{equation}
where $c_2 = 2 \|\boldsymbol{P}_{long}\|\|\boldsymbol{A}_{cl}\|$.
To analyze the stability of the complete system, the following composite Lyapunov function candidate is defined as
\begin{equation}
\label{eq:52}
    V_c = V_{lat} + \lambda V_{long}.
\end{equation}
Differentiating Eq. \eqref{eq:52} and substituting $\dot{V}_{lat}$ and $\dot{V}_{long}$ from Eqs. \eqref{eq:50} and \eqref{eq:51} lead to
\begin{equation}
\label{eq:53}
    \dot{V}_c \leq -\alpha_{lat}\|\boldsymbol{\zeta}_{lat}\|^2-\lambda\alpha_{long}\|\boldsymbol{\zeta}_{long}\|^2 + (c_1 + \lambda c_2)\|\boldsymbol{\zeta}_{lat}||\|\boldsymbol{\zeta}_{long}\|,
\end{equation} 
where $\alpha_{lat}=\lambda_{\min}(\boldsymbol{Q}_{lat})$ and $\alpha_{long} = \lambda_{\min}(\boldsymbol{Q}_{long})$. Applying Young's inequality to the third term in Eq. \eqref{eq:53} gives \begin{equation*}
(c_1+\lambda c_2)\|\boldsymbol{\zeta}_{lat}\|\|\boldsymbol{\zeta}_{long}\| \leq \frac{\epsilon_2}{2}(c_1+\lambda c_{2})\|\boldsymbol{\zeta}_{lat}\|^2 + \frac{1}{2\epsilon_2}(c_1+\lambda c_2)\|\boldsymbol{\zeta}_{long}\|^2, \end{equation*}  
where $\epsilon_2 > 0$ is a scalar introduced by Young's inequality.
Substituting the above inequality in Eq. \eqref{eq:53} results in
\begin{equation}
\label{eq:54}
 \dot{V}_c \leq -\alpha_{lat}\|\boldsymbol{\zeta}_{lat}\|^2-\lambda\alpha_{long}\|\boldsymbol{\zeta}_{long}\|^2+\frac{\epsilon_2}{2}(c_1+\lambda c_{2})\|\boldsymbol{\zeta}_{lat}\|^2 + \frac{1}{2\epsilon_2}(c_1+\lambda c_2)\|\boldsymbol{\zeta}_{long}\|^2.
\end{equation}
On further simplification by collecting terms from $\|\boldsymbol{\zeta}_{lat}\|^2$ and $\|\boldsymbol{\zeta}_{long}\|^2$ gives
\begin{equation}
\label{eq:55}
   \dot{V}_c\leq -\left(\alpha_{lat}-\frac{\epsilon_2}{2}(c_1+\lambda c_2)\right)\|\boldsymbol{\zeta}_{lat}\|^2 - \left(\lambda\alpha_{long}-\frac{1}{2\epsilon_2}(c_1 + \lambda c_2)\right)\|\boldsymbol{\zeta}_{long}\|^2.
\end{equation} 
For $\dot{V}_c$ to be negative definite, the following conditions are to be satisfied
\begin{equation}
\label{eq:56}
\left\{
\begin{aligned}
    &\alpha_{lat} - \frac{\epsilon_2}{2}(c_1 + \lambda c_2) > 0 \\
    &\lambda\alpha_{long} - \frac{1}{2\epsilon_2}(c_1 + \lambda c_2) > 0.
\end{aligned}
\right.
\end{equation}
By solving for $\epsilon_2$ from the two inequalities in Eq. \eqref{eq:56}, the following condition is obtained as $\epsilon_2 > 0$ such that
\begin{equation}
\label{eq:57}
    \frac{c_1+\lambda c_2}{2\lambda \alpha_{long}} < \epsilon_2 < \frac{2\alpha_{lat}}{c_1 + \lambda c_2}.
\end{equation}
%
%
Equation \eqref{eq:57} yields a design condition for $\lambda > 0$ that satisfies the inequality 
\begin{equation}\label{eq:58}
 (c_1 + \lambda c_2)^2 < 4 \lambda \alpha_{lat}\alpha_{long}.   
\end{equation} 
Choosing $\epsilon_2$ and $\lambda$, and satisfying the above conditions in Eqs. \eqref{eq:57} and \eqref{eq:58}, Eq. \eqref{eq:55} can be rewritten as
\begin{equation}\label{eq:58b}
    \dot{V}_c \leq -c\|\boldsymbol{\zeta}\|^2
\end{equation} 
where 
\begin{equation}\label{eq:c_con}
c=\text{min}\{\alpha_{lat}-\frac{\epsilon_2}{2}(c_1+\lambda c_2), \; \lambda \alpha_{long}-\frac{1}{2\epsilon_2}(c_1 + \lambda c_2)\}.
\end{equation} 
To ensure $c>0$, Eq.~\eqref{eq:56} must hold, which is achieved by choosing $\epsilon_2>0$ and $\lambda>0$
that satisfy Eqs.~\eqref{eq:57} and~\eqref{eq:58}, respectively.


\subsection{Closed-loop Stability of Integrated Observer-Controller System} \label{sec:closed_loop} 
The lateral and longitudinal control inputs are expressed as
    \begin{align}
    \label{eq:60}
    \begin{split}
        \boldsymbol{u}_{lat} &= -\boldsymbol{K}_{PID}\boldsymbol{x}_{lat} + \Delta_{lat}(\boldsymbol{e})\\
        \boldsymbol{u}_{long} &= -\boldsymbol{K}_{lqi}{\boldsymbol{x}_{long}}_{aug} + \Delta_{long}(\boldsymbol{e}),
        \end{split}
    \end{align}
where the terms $\Delta_{lat}(\boldsymbol{e})$ and $\Delta_{long}(\boldsymbol{e})$ represent the estimation error-induced perturbations in the lateral and longitudinal control inputs, respectively.
 
\subsubsection{Input-to-State Stability of the Tracking Error Dynamics}
The tracking error dynamics under observer-based output feedback are given by
\begin{equation}
    \dot{\boldsymbol{\zeta}} = f_c(\boldsymbol{\zeta}) + g_e(\boldsymbol{\zeta},\boldsymbol{e}),
\end{equation}
where $f_c(\boldsymbol{\zeta})$ denotes the nominal closed-loop dynamics and $g_e(\boldsymbol{\zeta,\boldsymbol{e}})$ represents the perturbation induced by the estimation error $\boldsymbol{e}$. This perturbation arises when the controller uses the estimated states $\hat{\boldsymbol{E}}_v$, reconstructed from the measured outputs $\boldsymbol{y}_v$, $\boldsymbol{b}_v$ and $\dot{\boldsymbol{b}}_v$, instead of the true states. Let us define a Lyapunov function candidate as 
\begin{equation}
    V_c = \boldsymbol{\zeta}^T\boldsymbol{P}_c\boldsymbol{\zeta}, \hspace{0.2cm} \boldsymbol{P}_c=\boldsymbol{P}_c^T>0.
\end{equation}
Since the closed loop matrix $\boldsymbol{A}_{CL}$ of the nominal tracking error dynamics is Hurwitz, $\boldsymbol{P}_c=\boldsymbol{P}_c^T>0$ is obtained from the solution of the Lyapunov equation $\boldsymbol{A}_{CL}^T\boldsymbol{P}_c+\boldsymbol{P}_c\boldsymbol{A}_{CL}=-\boldsymbol{Q}_c$ for a chosen $\boldsymbol{Q}_c=\boldsymbol{Q}_c^T>0$.
The time derivative of $V_c$ gives 
\begin{equation}\label{eq:60}
    \dot{V}_c(\boldsymbol{\zeta}) = \boldsymbol{\dot \zeta}^T\boldsymbol{P}_c\boldsymbol{\zeta} + \boldsymbol{\zeta}^T\boldsymbol{P}_c\boldsymbol{\dot \zeta}.
\end{equation}
%
Substituting the value of $\dot{\boldsymbol{\zeta}}$ in the above equation, the following relation is obtained as
\begin{equation}\label{eq:61}
    \dot{V}_c = 2\boldsymbol{\zeta}^T\boldsymbol{P}_cf_c(\boldsymbol{\zeta}) + 2 \boldsymbol{\zeta}^T\boldsymbol{P}_cg_e(\boldsymbol{\zeta},\boldsymbol{e}).
\end{equation} 
From the nominal stability result in Eq. \eqref{eq:58b}, it follows that $\dot{V}_c\leq -c\|\boldsymbol{\zeta}\|^2$. When $\boldsymbol{e}=\boldsymbol{0}$, $g_e(\boldsymbol{\zeta},\boldsymbol{0})=\boldsymbol{0}$, so Eq. \eqref{eq:61} reduces to the nominal case, and the nominal stability result therefore gives $2\boldsymbol{\zeta}^T\boldsymbol{P}_cf_c(\boldsymbol{\zeta}) \leq -c\|\boldsymbol{\zeta}\|^2$. Using the Cauchy-Schwarz inequality to bound the estimation error-induced term in Eq. \eqref{eq:61} yields $2\boldsymbol{\zeta}^T\boldsymbol{P}_cg_e(\boldsymbol{\zeta},\boldsymbol{e}) \leq 2\|\boldsymbol{\zeta}\|\|\boldsymbol{P}_c\|\|g_e(\boldsymbol{\zeta},\boldsymbol{e})\|.$

\begin{assumption}\label{ass:ge}
The estimation-error-induced perturbation satisfies $\boldsymbol g_e(\boldsymbol\zeta,\boldsymbol 0)=\boldsymbol 0$ and
\[
\|\boldsymbol g_e(\boldsymbol\zeta,\boldsymbol e)\|\le L_e\|\boldsymbol e\|
\quad\text{for all }\boldsymbol\zeta, \boldsymbol e,
\]
for some constant $L_e>0$ independent of $\boldsymbol\zeta$ and time.
\end{assumption}


\begin{remark}\label{Remark_3}
Assumption~\ref{ass:ge} is satisfied by the proposed controller. The controller uses the estimated
deviations $\hat E_{v1}$, $\hat E_{v2}$, $\hat E_{v3}$, which correspond to the estimated position
$\hat x=-\hat E_{v1}$, $\hat y=\hat E_{v2}$, $\hat z=-\hat E_{v3}$. These enter the control law only
through two linear combinations with constant coefficients: the estimated glideslope deviation
$\hat d=\hat z-\hat x\tan 3^\circ$ in the longitudinal channel, and the estimated lateral velocity
$\hat{\dot y}=(\hat y-y_{\rm ref})/\tau_y$ in the lateral channel. All other feedback states are
measured. Hence, $\boldsymbol g_e$ is linear in the position-estimation errors, with constant
coefficients that depend only on the controller gains. Moreover, since $\hat E_{v3}=1/\hat\eta$ is
Lipschitz in $\hat\eta$ on the set $\hat\eta\ge\eta_{\min}>0$, the position-estimation errors satisfy
$\|\hat{\boldsymbol E}_v-\boldsymbol E_v\|\le c_E\|\boldsymbol e\|$ for some constant $c_E$. Therefore,
$\|\boldsymbol g_e\|\le L_e\|\boldsymbol e\|$, where $L_e$ follows from the controller gains and $c_E$.
\end{remark}

From Assumption~\ref{ass:ge}, the bound on the estimation error-induced term becomes $2\boldsymbol{\zeta}^T\boldsymbol{P}_cg_e(\boldsymbol{\zeta,\boldsymbol{e}}) \\\leq 2\|\boldsymbol{P}_c\|\,L_e\,\|\boldsymbol{\zeta}\|\|\boldsymbol{e}\|$. Applying Young's inequality to the estimation error-induced term gives
\begin{equation} 2\boldsymbol{\zeta}^T\boldsymbol{P}_cg_e(\boldsymbol{\zeta},\boldsymbol{e}) \leq \epsilon_3\|\boldsymbol{\zeta}\|^2 + \frac{1}{\epsilon_3}\|\boldsymbol{P}_c\|^2L_e^2\|\boldsymbol{e}\|^2,   \end{equation} 
where $\epsilon_3 > 0$ is a scalar introduced by Young's inequality.
Substituting the bounds for both terms in Eq. \eqref{eq:61} leads to
 \begin{equation}
     \dot{V}_c \leq -(c-\epsilon_3)\|\boldsymbol{\zeta}\|^2 + \frac{1}{\epsilon_3}\|\boldsymbol{P}_c\|^2L_e^2\|\boldsymbol{e}\|^2. 
 \end{equation} 
Defining $c_{ISS} = (c-\epsilon_3)$ and $k_e = \|\boldsymbol{P}_c\|^2L_e^2/\epsilon_3$, the above inequality can be written as
\begin{equation}
\label{eq:64}
    \dot{V}_c \leq -c_{ISS}\|\boldsymbol{\zeta}\|^2 + k_e\|\boldsymbol{e}\|^2.
\end{equation} 
For the tracking error term to be negative definite, $\epsilon_3$ is chosen such that $0 < \epsilon_3 < c$. $k_e > 0$ is a constant determined by the bounds on the estimation error-induced perturbations. Consider the Lyapunov bound given by $\beta_1\|\boldsymbol{\zeta}\|^2 \leq V_c(\boldsymbol{\zeta}) \leq \beta_2\|\boldsymbol{\zeta}\|^2$, where $\beta_1 = \lambda_{min}(\boldsymbol{P}_c)$ and $\beta_2 = \lambda_{max}(\boldsymbol{P}_c)$. From the upper bound, $\|\boldsymbol{\zeta}\|^2 \geq V_c/\beta_2$ can be represented. Substituting this into the inequality in Eq. \eqref{eq:64} results in
 \begin{equation}
   \dot{V}_c \leq -\frac{c_{ISS}}{\beta_2}V_c + k_e\|\boldsymbol{e}\|^2.  
 \end{equation} Defining $a = C_{ISS}/\beta_2> 0$, the above equation can be expressed as
 \begin{equation}
 \label{eq:65}
     \dot{V}_c \leq -aV_c + k_e\|\boldsymbol{e}\|^2.
 \end{equation} 
Rearranging terms in Eq. \eqref{eq:65}, the following form is obtained as
 \begin{equation}
     \dot{V}_c + aV_c \leq k_e\|\boldsymbol{e}\|^2.
 \end{equation} 
Multiplying both sides by $e^{at}$, integrating the above equation from $t_0$ to $t$, and dividing by the same factor ($e^{at}$) gives 
 \begin{equation}
     V_c(t) \leq V_c(t_0)e^{-aT} + k_e \int_{t_0}^{t}e^{-a(t-s)}\|\boldsymbol{e}(s)\|^2ds,
 \end{equation} where $T = t-t_0$. Defining $
\|\boldsymbol{e}\|_{{\infty},[t_0,t]}
=
\sup_{s\in[t_0,t]}\|\boldsymbol{e}(s)\|
$ and simplifying the above equation yields
\begin{equation}
    V_c(t) \leq V_c(t_0)e^{-aT} + \frac{k_e}{a}(1-e^{-at})\|\boldsymbol{e}\|_{\infty,[t_0,t]}^2.
\end{equation} 
Using the Lyapunov bound, $\beta_1\|\boldsymbol{\zeta}\|^2 \leq V_c \leq \beta_2\|\boldsymbol{\zeta}\|^2$, the following bound is obtained as
\begin{equation}
\label{eq:69}
    \|\boldsymbol{\zeta}(t)\| \leq \sqrt{\frac{\beta_2}{\beta_1}}e^{-aT/2}\|\boldsymbol{\zeta}(t_0)\| + \sqrt{\frac{k_e}{a\beta_1}}\|\boldsymbol{e}\|_{\infty,[t_0,t]}.
\end{equation}
Comparing the above equation with the standard ISS results given by the following relation
\begin{equation}
\label{eq:66}
    \|\boldsymbol{\zeta}(t)\| \leq \beta(\|\boldsymbol{\zeta}(t_0)\|,t-t_0) + \gamma_e(\|\boldsymbol{e}\|_{\infty,[t_0,t]}),
\end{equation} 
yields $\beta(r,T) = \sqrt{\beta_2/\beta_1}re^{-aT/2}$ and $\gamma_e(s) = \sqrt{k_e/a\beta_1}s$. Here, $\beta$ is a class-$\mathcal{KL}$ function and $\gamma_e$ is a class $\mathcal{K}$ function. Hence, the combined tracking error system is input-to-state stable with respect to the observer estimation error.
%

\subsubsection{Stability of the closed-loop system}
The closed-loop system includes the aircraft dynamics, high-gain observer, and the output-feedback controller for the lateral and longitudinal directions. To prove the stability of the complete system, a composite Lyapunov function candidate is chosen as 
\begin{equation}
\label{eq:67}
    V(\boldsymbol{\zeta},\boldsymbol{e}) = V_c(\boldsymbol{\zeta}) + \lambda_cV_e(\boldsymbol{e}),
\end{equation} where $\lambda_c>0$. The time derivative of the Lyapunov function is given by
\begin{equation}
\label{eq:68}
    \dot{V}(\boldsymbol{\zeta},\boldsymbol{e}) = \dot{V}_c(\boldsymbol{\zeta}) + \lambda_c\dot{V}_e(\boldsymbol{e}).
\end{equation}
Substituting for $\dot{V}_c$ from Eq. \eqref{eq:55} and $\dot{V}_e$ from Eq. \eqref{eq:35}, the following inequality is obtained as
\begin{equation}
\label{eq:69}
\begin{split}
    \dot{V}(\boldsymbol{\zeta},\boldsymbol{e}) \leq& -\left(\alpha_{lat}-\frac{\epsilon_2}{2}(c_1+\lambda c_2)\right)\|\boldsymbol{\zeta}_{lat}\|^2 - \left(\lambda\alpha_{long}
    -\frac{1}{2\epsilon_2}(c_1 + \lambda c_2)\right)\|\boldsymbol{\zeta}_{long}\|^2\\
    &-\lambda_c\left(\frac{\lambda_{min}(\boldsymbol{Q})\tau}{2}-r\tau^3L_{\phi}^2c_{\eta}\right)\|\boldsymbol{e}\|^2.
    \end{split}
\end{equation} The simplified version of the above equation results in
\begin{equation}
\label{eq:70}
    \dot{V}(\boldsymbol{\zeta},\boldsymbol{e}) \leq -c\|\boldsymbol{\zeta}\|^2 -\lambda_c\lambda_2\|\boldsymbol{e}\|^2,
\end{equation} 
where $c = \text{min}\{\alpha_{lat}-\frac{\epsilon_2}{2}(c_1 + \lambda c_2),\lambda\alpha_{long}-\frac{1}{2\epsilon_2}(c_1 + \lambda c_2)\}$ and $\lambda_2 = \left(\frac{\lambda_{min}(\boldsymbol{Q})\tau}{2}-r\tau^3L_{\phi}^2c_{\eta}\right)$. Selecting $\epsilon_2$ and $\lambda$ to satisfy Eqs. \eqref{eq:57} and \eqref{eq:58}, respectively, ensures that c > 0. By comparing $\lambda_1$ and $\lambda_2$, it follows that $\lambda_2 = \tau^2 \lambda_1$. Choosing $\tau<\tau*$ as in Eq. \eqref{eq:37} guarantees $\lambda_1 > 0$, and therefore $\lambda_2 > 0$. Since $\dot{V}(\boldsymbol{\zeta},\boldsymbol{e})$ is negative definite, the closed-loop system is asymptotically stable. 

\section{Simulation Results and Performance Evaluation}\label{sec:results}
In this section, the description of the chosen test conditions for simulation of the proposed position-based visual servoing scheme is presented. The application illustrated is a civil aircraft landing on a runway.

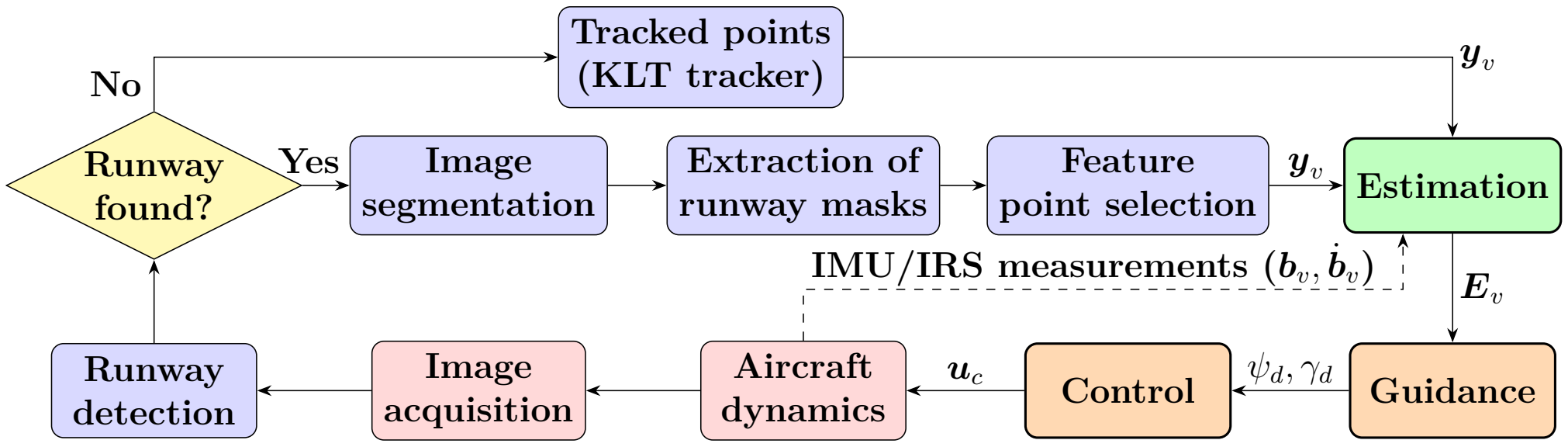
\begin{figure}[htbp]
\centering
\resizebox{0.8\linewidth}{!}{%
\begin{tikzpicture}[>=Stealth, font=\normalsize\bfseries,
  blk/.style={draw, rounded corners, align=center, minimum height=1.1cm, minimum width=2.4cm},
  vis/.style={blk, fill=blue!15},                 
  estb/.style={blk, fill=green!25, thick},        
  gc/.style={blk, fill=orange!30, thick},         
  plant/.style={blk, fill=red!15},               
  dec/.style={draw, diamond, aspect=2, fill=yellow!35, align=center, inner sep=1pt}]  
\node[dec]  (found) at (0,0)      {Runway\\found?};
\node[vis]  (seg)   at (3.8,0)    {Image\\segmentation};
\node[vis]  (mask)  at (7.6,0)    {Extraction of\\runway masks};
\node[vis]  (feat)  at (11.4,0)   {Feature\\point selection};
\node[estb] (est)   at (15.2,0)   {Estimation};
\node[vis]  (klt)   at (6.4,1.5)  {Tracked points\\(KLT tracker)};
\node[vis]   (det)  at (0,-2.4)    {Runway\\detection};
\node[plant] (acq)  at (3.8,-2.4)  {Image\\acquisition};
\node[plant] (ac)   at (7.6,-2.4)  {Aircraft\\dynamics};
\node[gc]    (ctrl) at (11.4,-2.4) {Control};
\node[gc]    (guid) at (15.2,-2.4) {Guidance};
\draw[->] (found) -- node[above, xshift=-0.2cm]{Yes} (seg);
\draw[->] (seg) -- (mask);
\draw[->] (mask) -- (feat);
\draw[->] (feat) -- node[above, inner sep=2pt]{$\boldsymbol{y}_v$} (est);
\draw[->] (found.north) |- node[pos=0.25, left]{No} (klt.west);
\draw[->] (klt.east) -| node[right, inner sep=2pt]{$\boldsymbol{y}_v$}(est.north);
\draw[->] (est) -- node[right, inner sep=2pt]{$\boldsymbol{E}_v$} (guid);
\draw[->] (guid) -- node[above, inner sep=2pt]{$\psi_d,\gamma_d$} (ctrl);
\draw[->] (ctrl) -- node[above, inner sep=2pt]{$\boldsymbol{u}_c$} (ac);
\draw[->] (ac) -- (acq);
\draw[->] (acq) -- (det);
\draw[->] (det) -- (found);
\draw[->, dashed] (ac.north) -- ++(0,0.6) -| ([xshift=0.7cm]est.south west);
\node[above, inner sep=1pt] at ($(ac.north)+(3.4,0.6)$)
  {IMU/IRS measurements ($\boldsymbol{b}_v,\dot{\boldsymbol{b}}_v$)};
\end{tikzpicture}}
\caption{Block diagram of position-based visual servoing (PBVS) for aircraft landing.}
\label{fig:PBVS}
\end{figure}

\begin{figure}\label{fig:evolution of obs}
    \centering
    \includegraphics[width=0.6\linewidth]{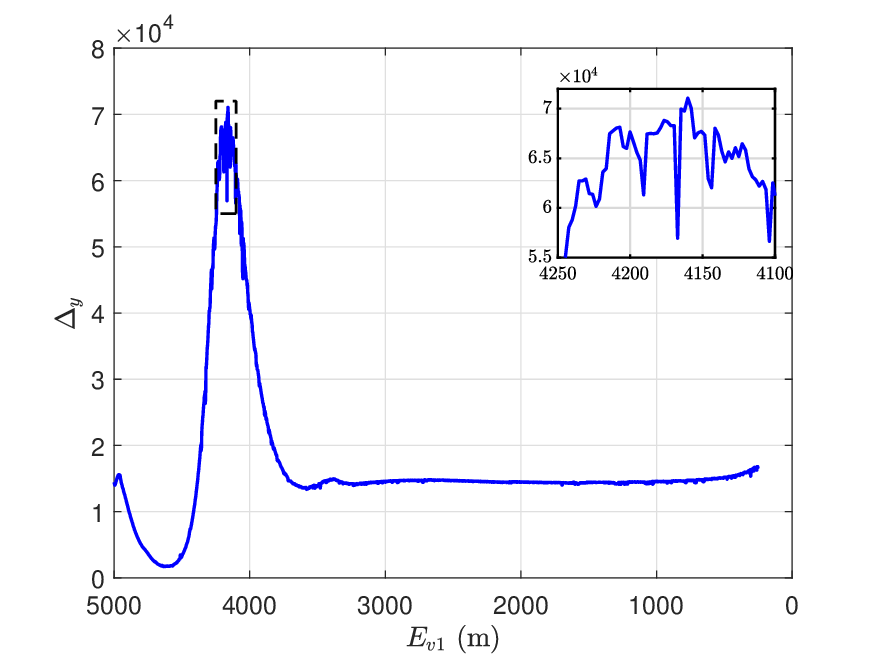}
    \caption{Evolution of the left-hand side of the observability condition in Eq.~\eqref{eq:8} versus along-track position $E_{v1}$.}
    \label{fig:placeholder}
\end{figure}

\begin{figure}
    \centering    \includegraphics[width=0.6\linewidth]{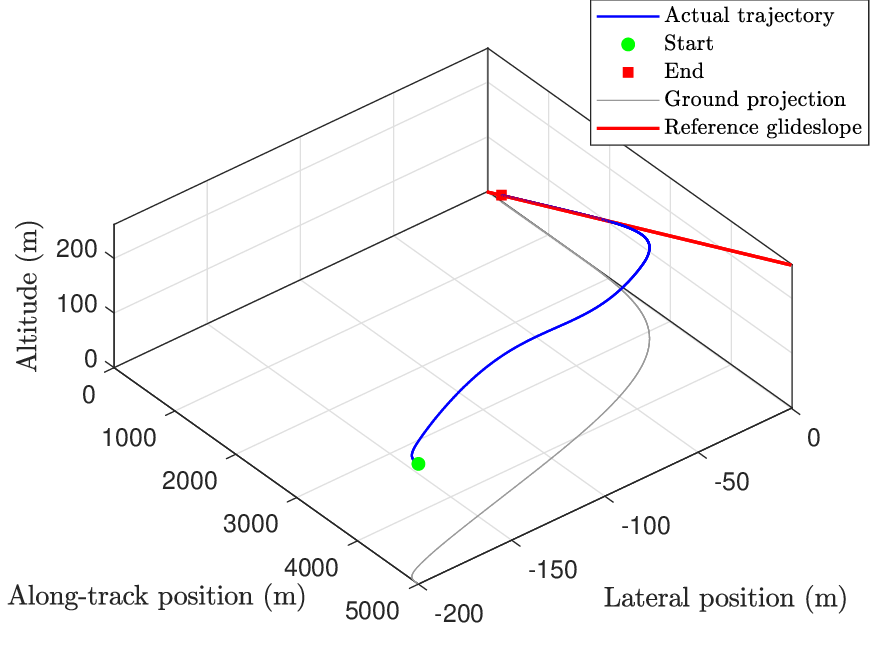}
    \caption{Aircraft 3D trajectory during the landing maneuver}
    \label{fig:aircrfat3d_trajectory}
\end{figure}

\begin{figure}
    \centering    \includegraphics[width=0.6\linewidth]{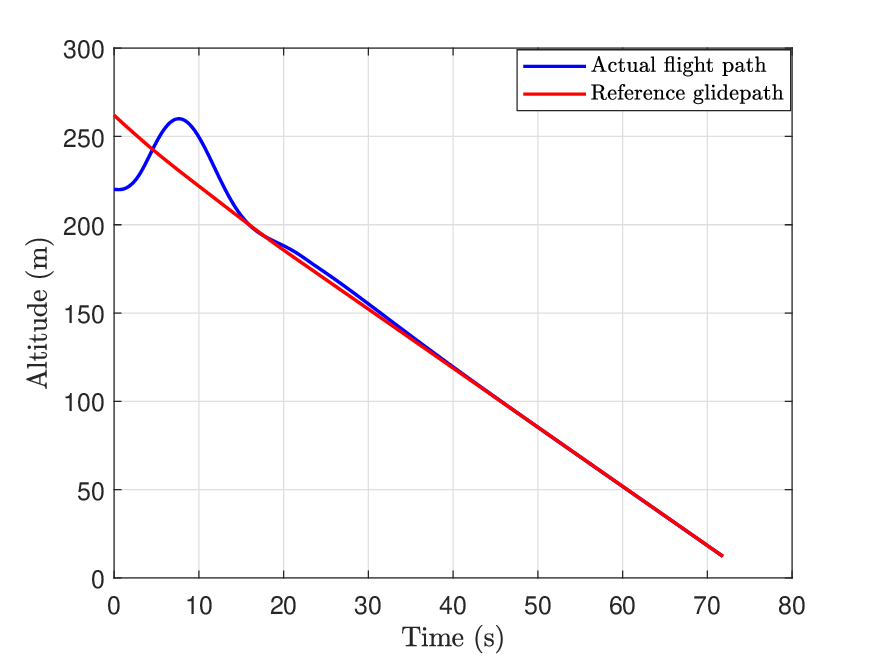}
    \caption{Glidepath tracking of aircraft (side view).}
    \label{fig:sideview}
\end{figure}

\begin{figure}
    \centering    \includegraphics[width=0.6\linewidth]{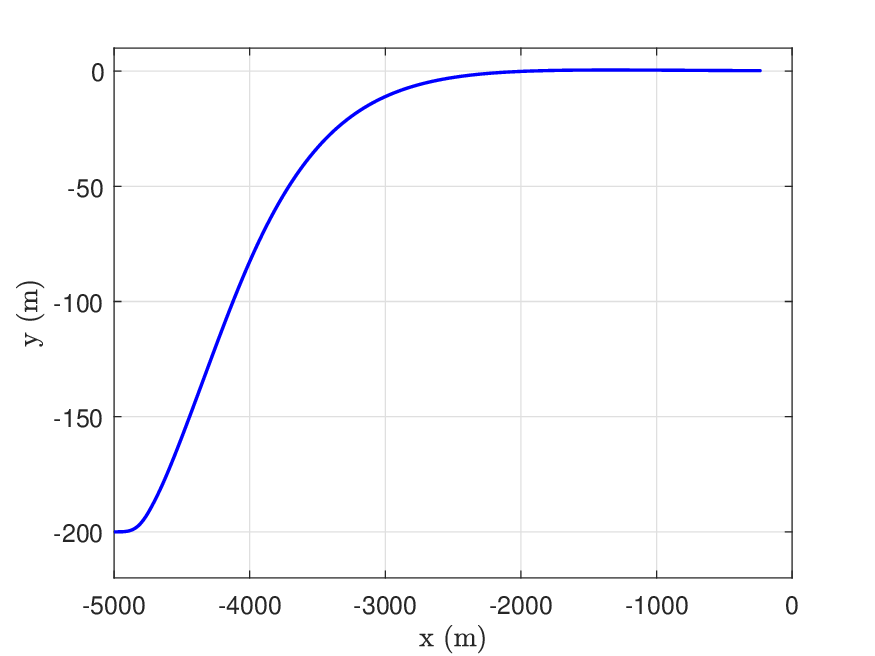}
    \caption{Top view of the aircraft trajectory.}
    \label{fig:topview}
\end{figure}

\begin{figure}
    \centering    \includegraphics[width=0.7\linewidth]{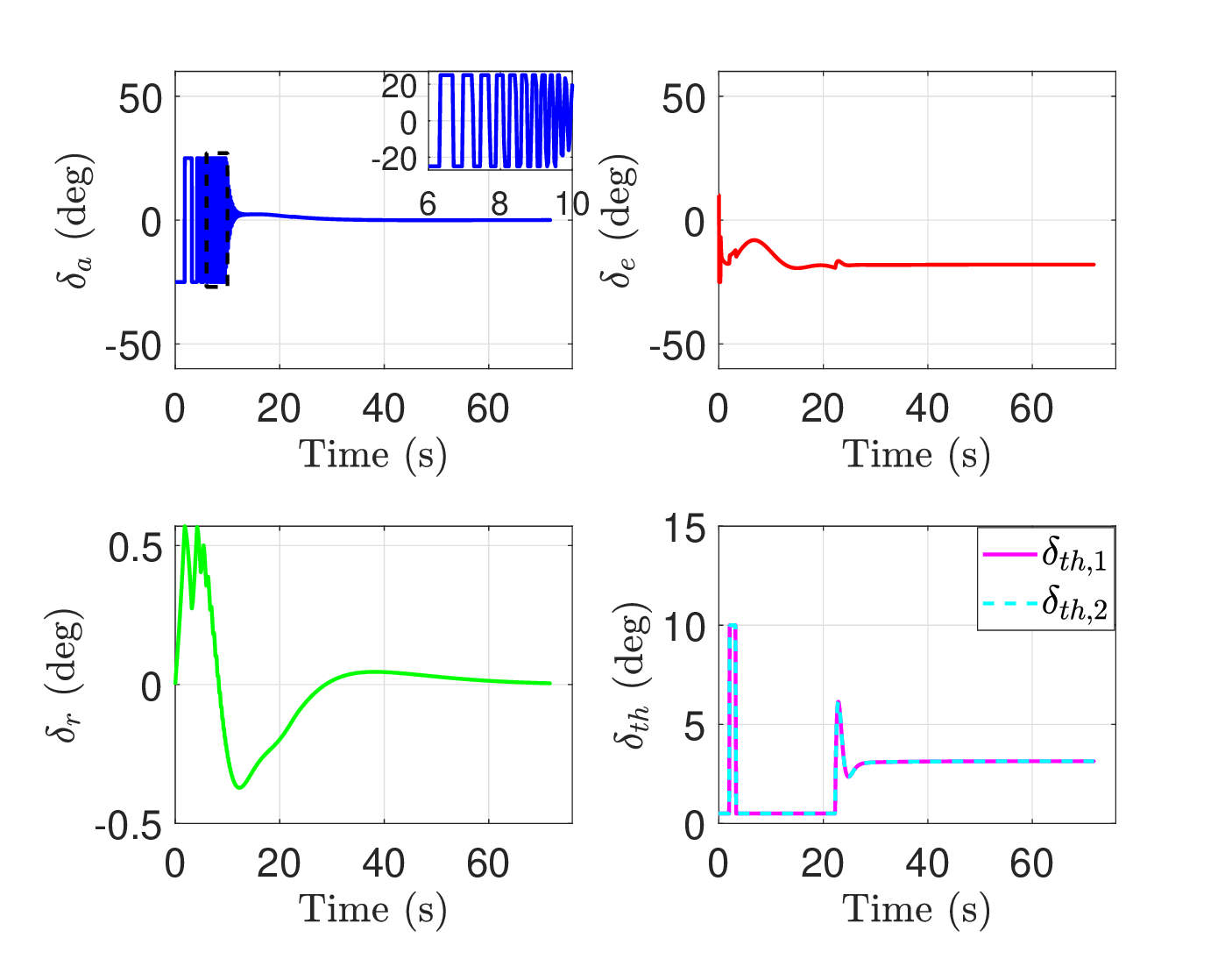}
    \caption{Control inputs to the aircraft.}
    \label{fig:CSFB}
\end{figure}

During the final approach phase, the objective is to track a glidepath reference trajectory. One approach could be to directly estimate the deviations of the aircraft with respect to the runway touchdown point denoted by $E$ in Fig.~\ref{fig:dev_not}. The glidepath ends at the point $E$, where the origin of an inertial frame is defined for navigation. But it has been proved that, during the landing phase, the observability is lost when tracking only the point $E$ \cite{gibert2015new}. For this case, a plot similar to Fig. \ref{fig:evolution of obs} is given in \cite{gibert2015new} to show that the observability condition is not satisfied throughout the maneuver. Since observability is lost when tracking only one point, the use of two points always maintains observability as described in the proof of Proposition \ref{proposition:2}. These points are the runway front corner points. Using the two mentioned points $\boldsymbol{P}'$ and $\boldsymbol{P''}$, the condition for observability given by Eq.~\eqref{eq:8} is satisfied, as seen in Fig.~\ref{fig:evolution of obs}. Therefore, the selected key feature points are the left and right front corner points at the runway threshold marker. By estimating the deviation from these points and knowing that the runway touchdown point is located at a distance of $300$ m from the start of the runway, the required deviations can be obtained and given as input to the guidance laws. The deviations to be estimated are illustrated in Fig. \ref{fig:dev_not}. 
The results of the deviations, $\boldsymbol{E}_v = \begin{bmatrix} E_{v1}& E_{v2} &E_{v3}\end{bmatrix}^T$, i.e., the position of the point $E$ in the virtual frame, can be computed once the coordinates of the points $\boldsymbol{P}'$ and $\boldsymbol{P}''$ are obtained. Figure \ref{fig:aircrfat3d_trajectory} shows the 3D trajectory of the landing maneuver, where the aircraft is tracking a glide slope trajectory. The side and top views of the trajectory of the aircraft are shown in Figs. \ref{fig:sideview} and \ref{fig:topview}, respectively. The control inputs to the aircraft for the glidepath trajectory tracking are shown in Fig. \ref{fig:CSFB}. The complete algorithm for the position-based visual servoing (PBVS) consists of image acquisition, image processing, estimation design to obtain aircraft deviations relative to the runway touchdown point, and guidance law applied to the aircraft dynamics for the landing maneuver. Figure \ref{fig:PBVS} describes the process in block diagram form. The results presented in the latter part of this section are for a landing trajectory, where the initial actual positions are selected as (in $\text{m}$)
%
%

\begin{equation}
\label{eq:71}
    \boldsymbol{E}_v =\begin{bmatrix}
    5000 & -200 & 220
    \end{bmatrix}^T,
\end{equation} 
and the high-gain observer is initialized as (in $\text{m}$)
\begin{equation}
\label{eq:72}
    \begin{bmatrix} 
    \hat{P}_{v1}' & \hat{P}_{v2}' & \hat{P}_{v1}'' & \hat{P}_{v2}'' & \hat{P}_{v3}'
    \end{bmatrix}^T = \begin{bmatrix} 
    6500 & -340 & 7500 & -260 & 330
    \end{bmatrix}^T.
\end{equation}
The weighting matrices for the LQI controller (longitudinal control) were selected as
\begin{equation}
\begin{aligned}
\label{eq:26}
    \boldsymbol{Q}_{\text{lqi}} &= \begin{bmatrix}
        0.05 & 0 & 0 & 0 & 0\\
        0 & 0.5 & 0 & 0 & 0\\
        0 & 0 & 2000 & 0 & 0\\
        0 & 0 & 0 & 20 & 0\\
        0 & 0 & 0 & 0 & 10000
    \end{bmatrix}, \qquad
    \boldsymbol{R}_{\text{lqi}} &= \begin{bmatrix}
        0.1 & 0\\
        0 & 1
    \end{bmatrix} .
\end{aligned} 
\end{equation}
The PID gains used in the lateral control were set to $K_p = -1500$, $K_i = -0.2$, and $K_d = -0.5$.
From the knowledge of the coordinates of points $\boldsymbol{P}'$ and $\boldsymbol{P}''$ in the camera frame, their coordinates in the virtual frame can be obtained using the rotation matrix $^{v}\boldsymbol{R}_c$. Since the two frames differ only by a rotation, the transformation follows directly from the relations, $P_{v}' = {}^{v}\boldsymbol{R}_{c} P_{c}'$ and $P_{v}'' = {}^{v}\boldsymbol{R}_{c}P_{c}''$.
\begin{remark}
    For a civil aircraft, it is reasonable to assume that the orientation of the aircraft is known precisely from the inertial reference system (IRS). The roll angle $\phi$ and the pitch angle $\theta$ are measured with good accuracy; the heading offset, $\Delta\psi$, can be computed from the knowledge of the runway heading or the vanishing point of two sidelines of the runway. The rotation matrix between the frames $F_c$ and $F_v$, denoted by ${}^{v}\boldsymbol{R}_{c}$, is therefore considered to be known from the measurements.
\end{remark}


Additional required information is the dynamics of the camera, which are assumed to be known to us with sufficient accuracy using the IRS and given by Eq. \eqref{eq:6}. The observer design uses this information to estimate the unknown vector $\boldsymbol{\mathcal{P}}_v$, yielding the estimate $\hat{\boldsymbol{\mathcal{P}}}_v$ in the virtual frame, and consequently, the deviation estimates, $\hat{\boldsymbol{E}}_v$, are derived.

\subsection{Results on Synthetic Images Obtained from Image Processing}
\begin{figure}[htbp]
    \centering    \includegraphics[width=0.6\linewidth]{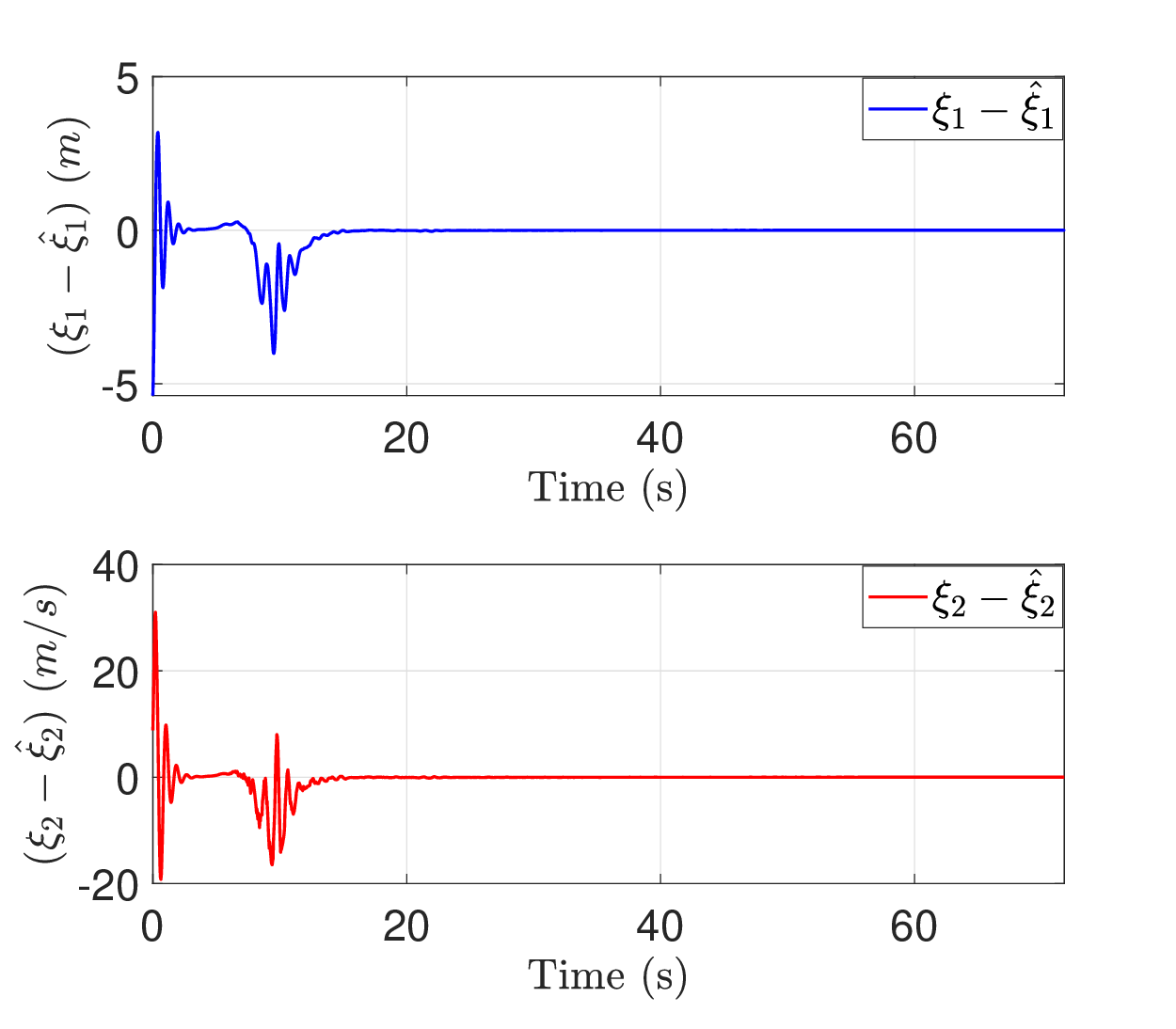}
    \caption{Convergence of the transformed variable $\boldsymbol{\xi}$.}
    \label{fig:xi_results}
\end{figure}

\begin{figure}[htbp]
    \centering    \includegraphics[width=0.6\linewidth]{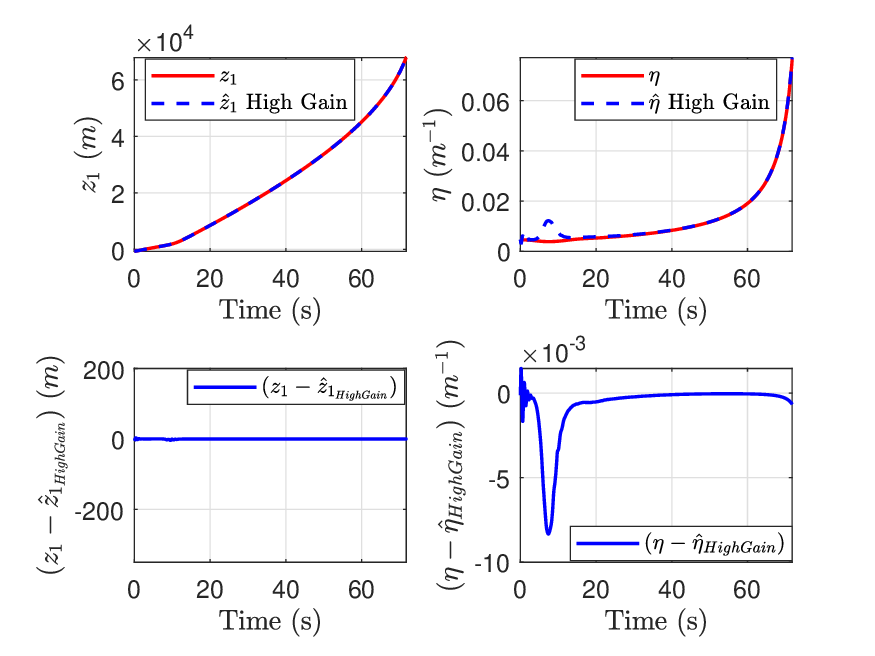}
    \caption{\textbf{Top left -} Measurement variable $z_1$ and its estimate, \textbf{Top right -} Altitude inverse $\eta$ and its estimate, and \textbf{Bottom two plots -} Corresponding estimation errors.}
    \label{fig:z1eta}
\end{figure}

To get realistic evaluations of the PBVS scheme, synthetic images are generated in closed-loop control in FlightGear, as described in Section \ref{sec:control}. A Simulink model of the Research Civil Aircraft Model (RCAM) is interfaced with FlightGear \cite{10.1007/BFb0113858}. A visualization of the aircraft motion with the predefined initial conditions with respect to the San Francisco Airport runway 10L  is captured for image processing. The image processing algorithm is a YOLOv8-based image segmentation of the runway in the captured image sequence \cite{cheng2026vision}. Further, the feature extraction algorithm for the runway masks obtained is detailed in our previous conference paper \cite{ghosh2026efficient}. A Kanade-Lucas-Tomasi (KLT) tracker runs in parallel with the feature extraction algorithm. For instances of no runway detection, the measurements are filled using the KLT tracker algorithm, which is initialized from the first detection. This hybrid approach for obtaining the measurements is useful in case of no detection from the YOLOv8 segmentation, especially during large viewpoint variations in the alignment phase. The results obtained from the high-gain observer are presented in Figs. \ref{fig:xi_results} and \ref{fig:z1eta}, which show the convergence of both the variables $z_1$ and $\eta$ to their true values.

\begin{figure}[htbp]
    \centering    \includegraphics[width=0.8\linewidth]{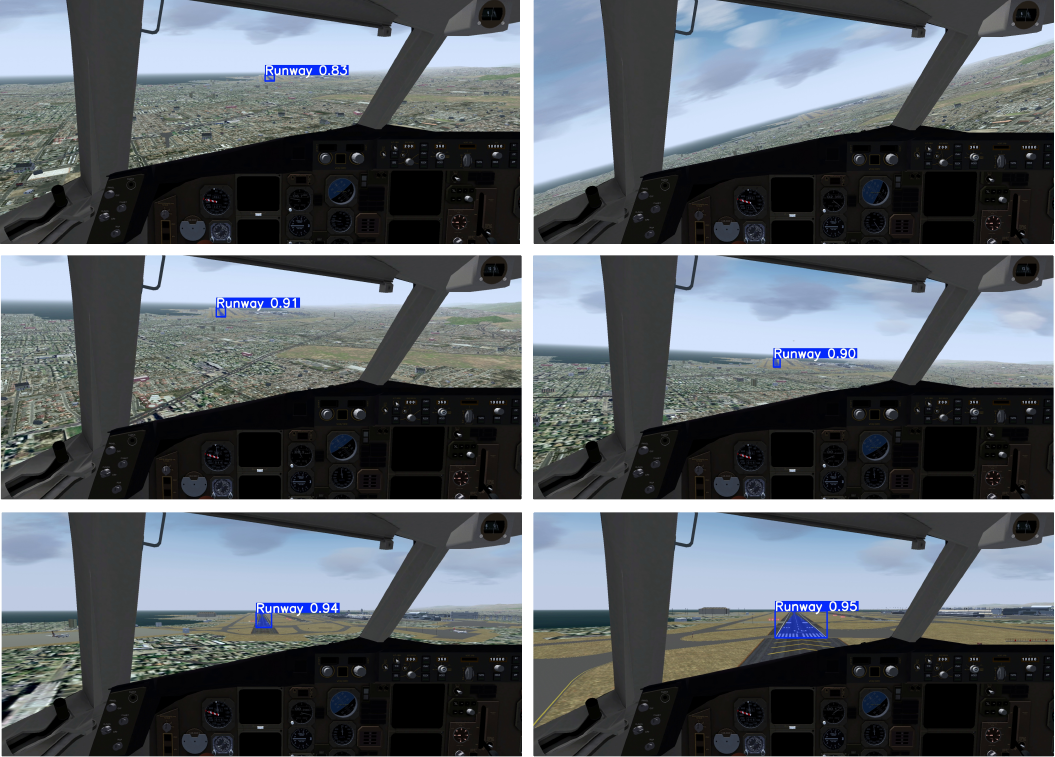}
    \caption{Representative frames from the aircraft landing approach (FlightGear synthetic landing on San Francisco Airport runway 10L).}
    \label{fig:imageseg}
\end{figure}

\begin{figure}[htbp]
    \centering    \includegraphics[width=0.6\linewidth]{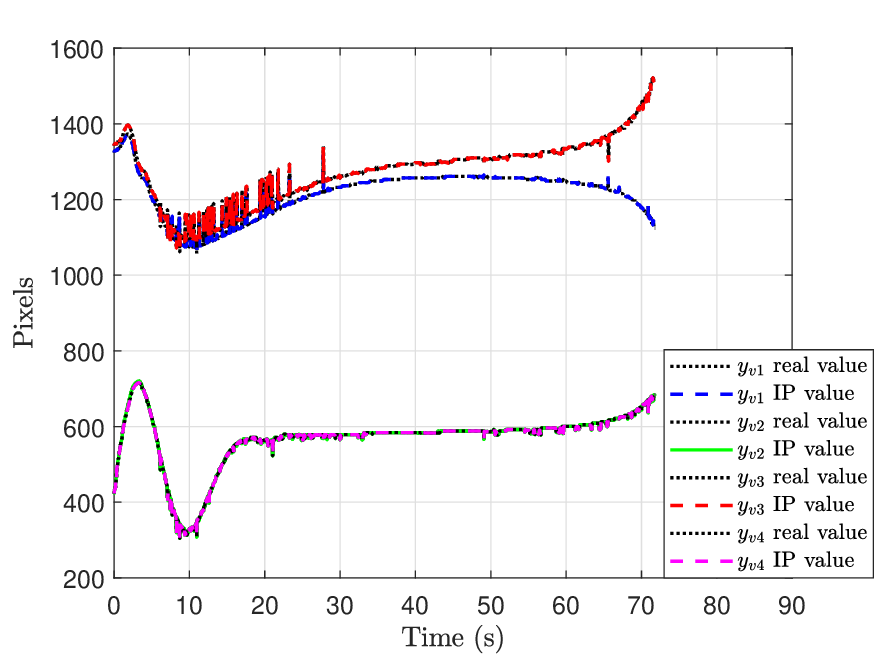}
    \caption{Variation of the expected pixel locations of the measurement vector $(\boldsymbol{y}_v)$ compared to image processing results.}
    \label{fig:IPresults}
\end{figure}

\begin{figure}[h!]
    \centering    \includegraphics[width=0.6\linewidth]{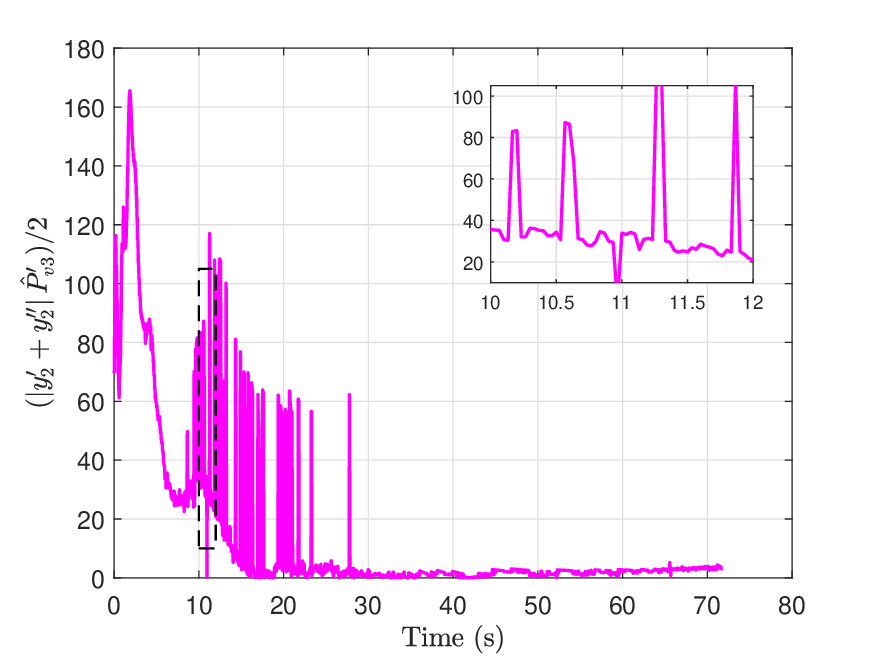}
    \caption{Lateral offset from image measurements.}
    \label{fig:lateral_error_measurements}
\end{figure}

\begin{figure}[h!]
    \centering
    \includegraphics[width=0.6\linewidth]{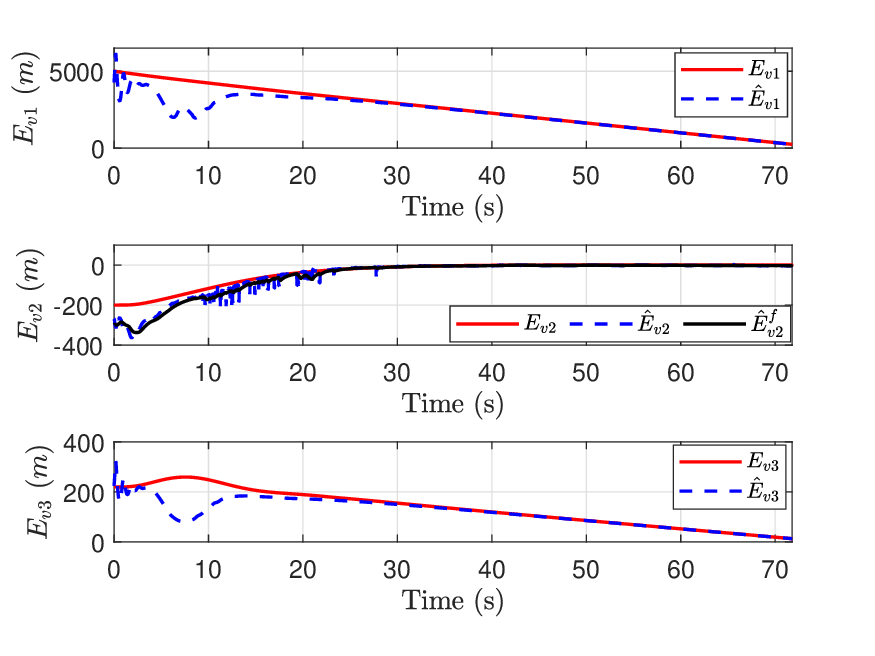}
    \caption{Deviation estimates ($E_{v1}, E_{v2}, E_{v3}$).}
    \label{fig:deviation_estimates}
\end{figure}

\begin{figure}[h!]
    \centering
    \includegraphics[width=0.6\linewidth]{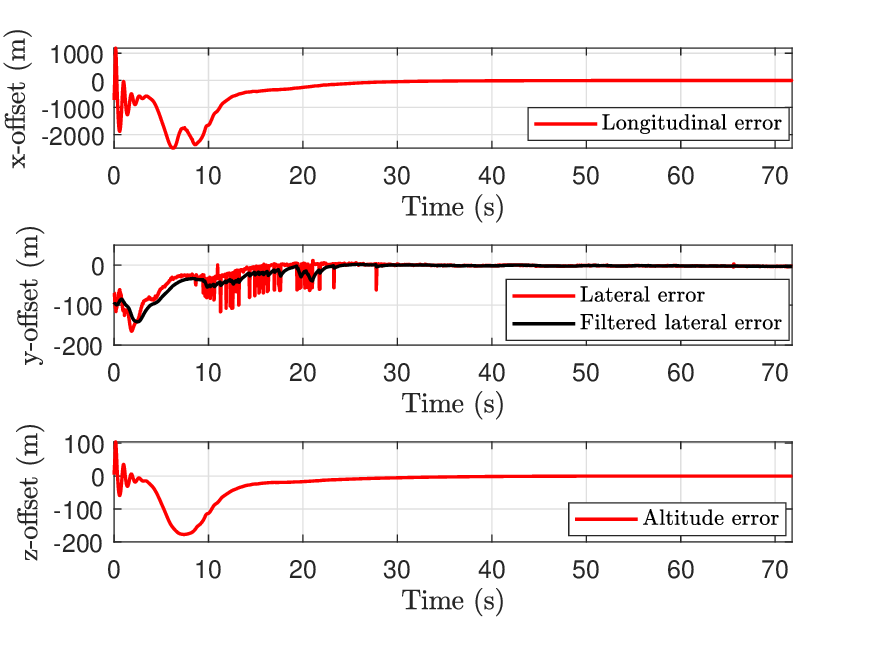}
    \caption{Errors in deviation estimates.}
    \label{fig:deviation_estimates_error}
\end{figure}

The segmentation results on the FlightGear image sequence are depicted in Fig. \ref{fig:imageseg}. The interesting results are the estimation of deviations of the aircraft with respect to the runway touchdown point $E$. The results present fast convergence of the estimates to the true deviations with good accuracy. In the transient phase, there is a spike due to the peaking phenomenon shown by the high-gain observer, and there is a small steady-state error, which is acceptable and can be fed to the guidance law.   
The deviation estimates can be easily determined from the high-gain observer estimates initialised by Eq. \eqref{eq:72}. The distance of the runway touchdown point along the runway axis is considered to be known from the threshold marker and is approximately 300 m. The measurements obtained from the segmentation and feature extraction algorithms are compared to the actual values from knowledge of the expected trajectory. Note that, the image processing results show good accuracy. The pixel values, or the position of the two feature points represented by the measurement vector $\boldsymbol{y}_v$, are depicted in Fig. \ref{fig:IPresults}.
Figure \ref{fig:deviation_estimates} presents the deviation estimates using the measurements from the image processing results. The results show that the high-gain observer estimates with an initial offset converge to the true values. The transient period has small oscillations, and there is acceptable noise in the lateral deviation channel. To mitigate these high-frequency oscillations in the lateral deviation estimates, a discrete-time first-order low-pass filter is applied to the lateral error prior to control allocation. The filter bandwidth is chosen sufficiently higher than the closed-loop lateral dynamics. This ensures negligible phase distortion while attenuating noise and reducing the actuator fluctuations. The lateral offset obtained from image measurements exhibits the effect of noise in the channel, as depicted in Fig. \ref{fig:lateral_error_measurements}. The error in deviation estimates is shown in Fig. \ref{fig:deviation_estimates_error}. Overall, the simulation results demonstrate that the proposed observer provides accurate state estimates, supporting its use in output-feedback tracking of the glidepath reference trajectory with PID and LQI controllers.


\subsection{Quantitative Performance Metrics}
The quantitative analysis of the estimation results, including a comparison of the lateral deviation estimates before and after low-pass filtering, is presented in Table~\ref{tab:estimation_metrics}. The metrics used to evaluate estimation accuracy, which are the root mean square error (RMSE) and a control-oriented metric for the lateral deviation estimate, are presented with and without filtering. Further, the RMSE results are shown after a certain time $t > t_{conv}$, where the convergence time, $t_{conv}$, is taken to be approximately 35 $\text{s}$. From Table \ref{tab:estimation_metrics}, it can be seen that the reductions in total variance and noise attenuation are 88.73\% and 42.62 \%, respectively.
\begin{figure}[htbp]
    \centering
    \includegraphics[width=0.6\linewidth]{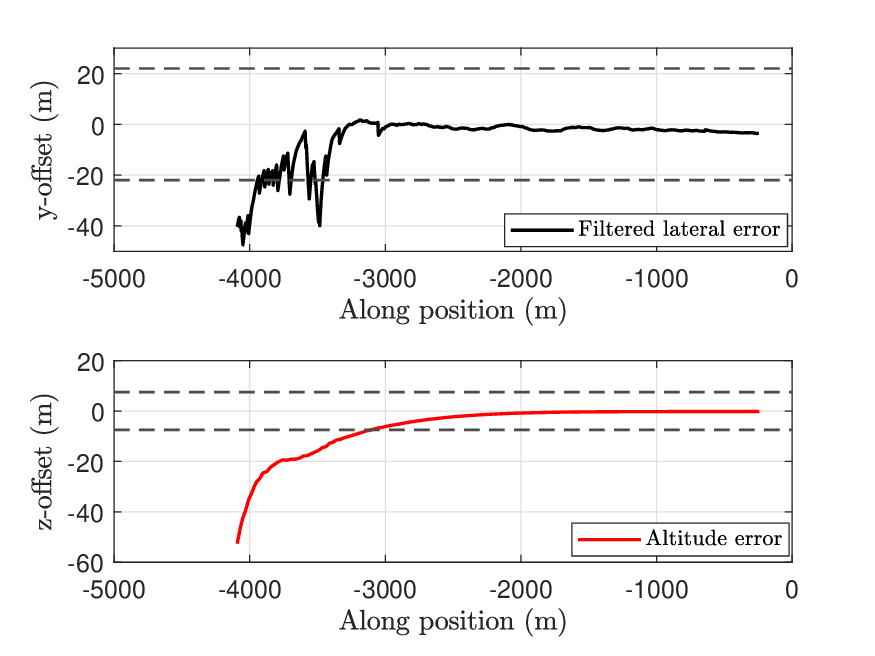}
    \caption{Lateral and altitude tracking errors versus along-track position, relative to their
    respective constraints (black dashed lines).}
    \label{fig:constraints}
\end{figure}
The RMSE values given in Table \ref{tab:estimation_metrics} are relative to the true values of the states. To verify the applicability of the estimation algorithm under realistic operating requirements, the constraints defined in \cite{burlion2020aircraft} are used. The set of constraints is provided by Airbus for vision-based control of an aircraft in the alignment (approach) phase and is given by  
\begin{align}
   -22 \hspace{0.2cm}\text{m} &\leq \text{lateral error} \leq 22 \hspace{0.2cm} \text{m}, \\
   -7.5 \hspace{0.2cm}\text{m} &\leq \text{altitude error} \leq 7.5 \hspace{0.2cm} \text{m} ,\\
   -3 \hspace{0.2cm}\text{deg} &\leq \gamma-\gamma_d \leq 3 \hspace{0.2cm} \text{deg} ,\\
   -15 \hspace{0.2cm}\text{deg} &\leq \psi \leq 15 \hspace{0.2cm} \text{deg} ,\\
   -5 \hspace{0.2cm}\text{deg} &\leq \phi \leq 5 \hspace{0.2cm} \text{deg} .\\\notag
\end{align}
For a civil aircraft, it is a reasonable assumption that the roll and pitch angles are known sufficiently well from the IRS. The heading difference can be estimated from the knowledge of the runway heading. The remaining unknowns are the position deviations. Figure~\ref{fig:constraints} therefore shows the lateral error and the altitude error as functions of the along-track position. This demonstrates that both the lateral error on the top plot in Fig.~\ref{fig:constraints} (also known as cross-track error) and the altitude error on the bottom plot in Fig.~\ref{fig:constraints} lie within these limits after a short period in the transient. Both errors converge to zero well before the flare phase, which begins at an along-track position of $x = -200$ m. 

\begin{figure}[htbp]
    \centering
    \includegraphics[width=0.6\linewidth]{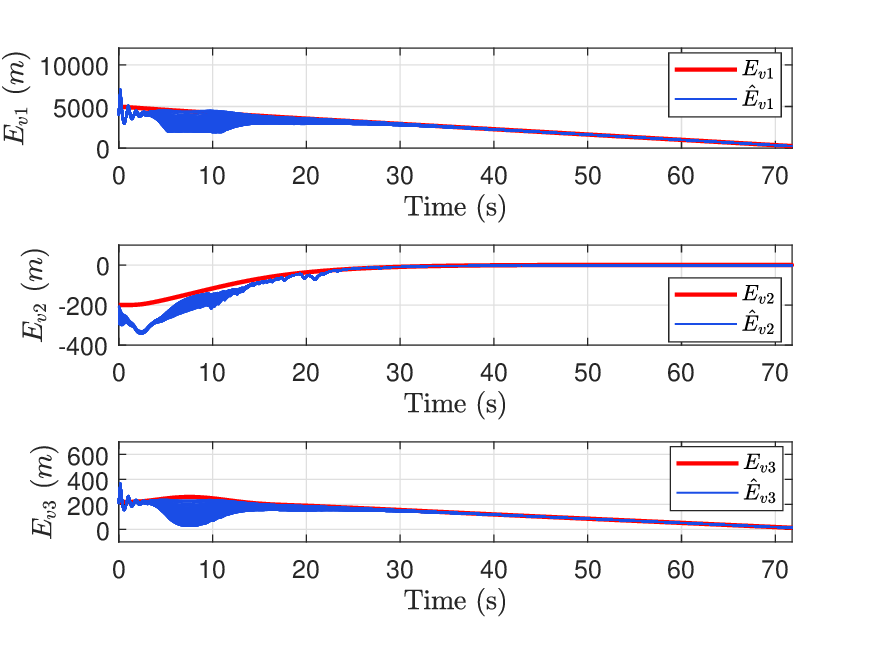}
    \caption{Deviation estimates ($E_{v1}, E_{v2}, E_{v3}$) for 100 random simulations}
    \label{fig:random_runs_tracking}
\end{figure}
\begin{figure}[htbp]
    \centering
    \includegraphics[width=0.6\linewidth]{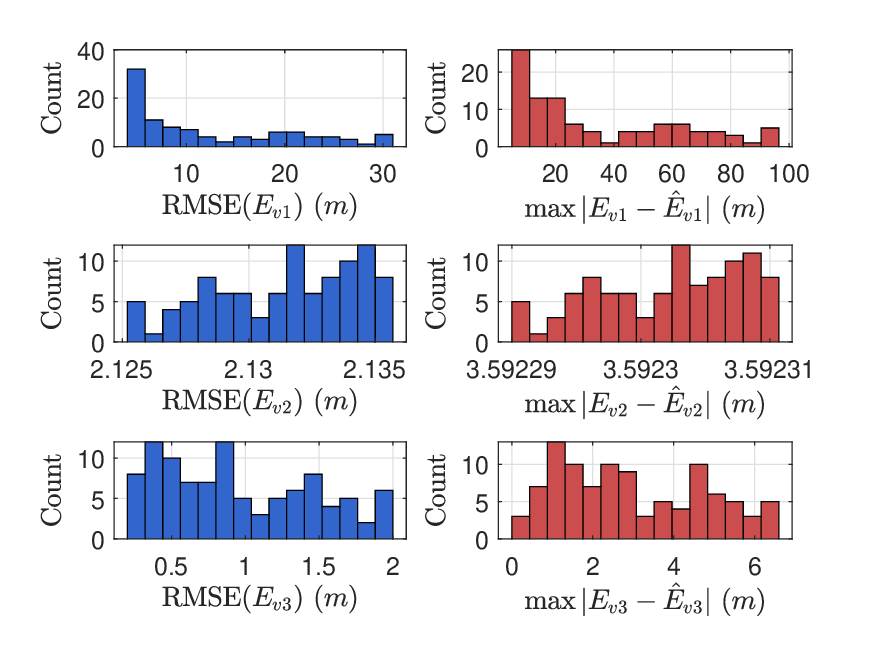}
    \caption{Histograms of the RMSE (left) and maximum absolute error (right) of the estimated
deviations $E_{v1}$, $E_{v2}$, $E_{v3}$ for $t\ge35$~s over 100 runs.}
    \label{fig:random_runs_histogram}
\end{figure}

\begin{table}[htbp]
\centering
\caption{Comparison studies: Estimation accuracy and signal quality.}
\label{tab:estimation_metrics}
\small
\renewcommand{\arraystretch}{1.15}

\begin{tabular*}{\columnwidth}{@{\extracolsep{\fill}} lcc}
\toprule
Metric & Unfiltered & Filtered \\
\midrule
RMSE $E_{v1}$ (m) & 9.93 & -- \\
RMSE $E_{v2}$ (m) & 2.20 & 2.13 \\
RMSE $E_{v3}$ (m) & 0.89 & -- \\
TV $E_{v2}$ (m)   & 218.06 & 24.57 \\
Noise attenuation & -- & 42.62 \%  \\
\bottomrule
\end{tabular*}
\end{table}
To assess the robustness of the high-gain observer, the estimation was repeated for 100 simulations with randomly chosen initial conditions. The position estimates $\hat{P}_v$ are computed from the observer states and measurements. Therefore, only the observer's states affect the transient. The initial inverse altitude estimate was therefore varied. The initial altitude guess $\hat P_{v3}(t_0)$ was drawn from a uniform distribution within $\pm 20$~m of the nominal value $214.2$~m. The initial state was set to $\hat\eta(t_0)=1/\hat P_{v3}(t_0)$, and the true initial altitude is $220~$m. The first run used the nominal initial guess, and the remaining initial states were unchanged. Fig.~\ref{fig:random_runs_tracking} shows the true deviations $(E_{v1},E_{v2},E_{v3})$ along with estimates from all the random runs. The estimates converged to the true values for all runs, and the spread between runs decreased within about $35$~s. Fig.~\ref{fig:random_runs_histogram} presents histograms for the RMSE and the maximum absolute error of $(E_{v1}, E_{v2}, E_{v3})$, both computed for $t\ge35$~s. It depicts the distribution of RMSE and maximum absolute error over the 100 random simulations. Table~\ref{tab:mc} presents the RMSE and max absolute error of the estimated deviations for $t\ge 35$~s over 100 simulations, with random initial altitude guesses. The mean RMSE is 12.36, 2.13, and 0.95~m for the deviations along $E_{v1}$, $E_{v2}$, and $E_{v3}$, respectively. The mean of the maximum absolute error is 34.27, 3.59, and 2.97 m along the longitudinal, lateral, and altitude directions, respectively. This indicates that the reduced-order high-gain observer provides acceptable estimation accuracy for a civil aircraft model equipped with an IMU and vision system.     

\begin{table}[htb]
\centering
\caption{Robustness study: estimation accuracy for $t\ge35$~s over 100 runs with random initial altitude guesses.}
\label{tab:mc}
\renewcommand{\arraystretch}{1.25}
\begin{tabular*}{\columnwidth}{@{\extracolsep{\fill}}l cc cc}
\toprule
\multirow{2}{*}{Deviation} & \multicolumn{2}{c}{RMSE (m)} & \multicolumn{2}{c}{Max. absolute error (m)} \\[-2pt]
  & Mean & Max & Mean & Max \\
\midrule
$E_{v1}$ & 12.36 & 30.40 & 34.27 & 95.14 \\
$E_{v2}$ & 2.13 & 2.14 & 3.59 & 3.59 \\
$E_{v3}$ & 0.95 & 1.99 & 2.97 & 6.46 \\
\bottomrule
\end{tabular*}
\end{table}

\section{Conclusions}\label{sec:conclusions}
This paper presented a solution for the visual estimation of aircraft deviations from the runway during the landing phase. A reduced-order high-gain observer was employed to estimate the states. A convergence proof for the reduced-order observer, along with a hybrid scheme for feature point selection from runway masks, obtained from a segmentation model trained on the landing approach runway detection (LARD) dataset \cite{ducoffe2023lard}, was also presented. The aircraft control was designed in two parts - a longitudinal controller based on LQI control and a lateral controller based on PID control. The estimation performance was quantitatively evaluated by comparing the estimated states with their true values and assessing the estimation accuracy, signal smoothness, and noise attenuation using the root-mean-square error (RMSE), total variation, and noise attenuation metrics. The estimation results converged to the true states in the presence of an initial offset and uncertainties in the model. The low-pass filter used in the lateral deviation channel provided a reduction in total variation and noise by 88.73 $\%$ and 42.62 $\%$, respectively. The RMSEs of deviation estimates in the along-track, lateral (filtered), and altitude directions were 9.93, 2.13, and 0.89 m, respectively. Further, the closed-loop stability proof was also derived, demonstrating the feasibility of the proposed estimation design in output feedback for trajectory tracking. 
Future work will include validating the proposed method on real images of aircraft landing. Another direction could be to analyze its performance for missing or intermittent visual measurements due to feature occlusion or tracking loss.


\section*{Declaration of competing interest}
The authors declare that they have no known competing interests or personal relationships that could have appeared to influence the work reported in this paper.
\section*{Acknowledgements}
The authors would like to express their gratitude to the Aeronautics Research and Development Board (AR\&DB), Defence Research and Development Organisation (DRDO), India, for providing their support and assistance through their sponsored project. The grant number is RD/0122-ARDB000-002 and titled ``Safe Vision Aided Landing Flight Control System.''

\appendix
\section{Research Civil Aircraft Model}
This appendix presents the nonlinear aircraft model adopted for the simulation and validation of the proposed approach. The model is based on the Research Civil Aircraft Model (RCAM) and describes the aircraft motion through its translational and rotational dynamics and the associated kinematic equations. \par
\emph{Notation:} Standard aerodynamic and mechanical quantities, such as the forces $\boldsymbol{F}$ and moments $\boldsymbol{M}$, the wing area $S$, the tail area $S_t$, and the coefficients $C_L$, $C_D$, $C_Y$, retain their conventional symbols.

\subsection{State and Control Vectors}
The nonlinear aircraft model (RCAM) comprises 12 states, defined as follows. These include the body-axis velocity components $u$, $v$ and $w$ along the $x$, $y$ and $z$ body axes, the body-axis angular rates $p$, $q$ and $r$ about the roll, pitch and yaw axes, the Euler angles $\phi$, $\theta$ and $\psi$ (roll, pitch and yaw) describing the orientation of the aircraft body frame with respect to the inertial frame, and the position $(x,y,z)$ of the aircraft in the inertial frame, which follows the north-east-down (NED) convention. The state vector $\boldsymbol{x}$ and the control vector $\boldsymbol{u}_c$ are given by
\begin{align*}
    \boldsymbol{x}   &= \begin{bmatrix} u & v & w & p & q & r & \phi & \theta & \psi & x & y & z \end{bmatrix}^T,\\
    \boldsymbol{u}_c &= \begin{bmatrix} \delta_a & \delta_e & \delta_r & \delta_{th1} & \delta_{th2} \end{bmatrix}^T .
\end{align*}
The control inputs are the aileron deflection $\delta_a$, the elevator deflection
$\delta_e$, the rudder deflection $\delta_r$, and the throttle settings $\delta_{th1}$ and $\delta_{th2}$ of engines~1 and~2, respectively.
The aircraft model parameters and their values are defined in Table \ref{table:2}.
\begin{table}[htbp]
\centering
\caption{Summary of aircraft model constants.}
\label{table:2}
\begin{tabular}{@{}lll@{}}
\toprule
\textbf{Constant} & \textbf{Value} & \textbf{Description} \\
\midrule
$m$ & $120000$ kg & Aircraft total mass \\
$\bar{c}$ & $6.6$ m & Mean aerodynamic chord \\
$l_t$ & $24.8$ m & Distance between tail AC and body \\
$S$ & $260$ m$^2$ & Wing platform area \\
$S_t$ & $64$ m$^2$ & Tail platform area \\
$X_{cg}$ & $0.23\bar{c}=1.518$ m & CoG x-position \\
$Y_{cg}$ & $0$ m & CoG y-position \\
$Z_{cg}$ & $0.1\bar{c}=0.66$ m & CoG z-position \\
$X_{ac}$ & $0.12\bar{c}=0.792$ m & Aerodynamic center x-position \\
$Y_{ac}$ & $0$ m & Aerodynamic center y-position \\
$Z_{ac}$ & $0$ m & Aerodynamic center z-position \\
$X_{apt1}$ & $0$ m & Engine 1 thrust x-position \\
$Y_{apt1}$ & $-7.94$ m & Engine 1 thrust y-position \\
$Z_{apt1}$ & $-1.9$ m & Engine 1 thrust z-position \\
$X_{apt2}$ & $0$ m & Engine 2 thrust x-position \\
$Y_{apt2}$ & $7.94$ m & Engine 2 thrust y-position \\
$Z_{apt2}$ & $-1.9$ m & Engine 2 thrust z-position \\
$\rho$ & $1.225$ kg/m$^3$ & Air density \\
$g$ & $9.81$ m/s$^2$ & Gravitational acceleration \\
$\frac{d\varepsilon}{d\alpha}$ & $0.25$ & Downwash gradient \\
$\alpha_{L0}$ & $-11.5^\circ$ & Zero lift angle of attack \\
$n$ & $5.5$ rad$^{-1}$ & Lift slope (linear region) \\
$a_3$ & $-768.5$ & Cubic lift coefficient term \\
$a_2$ & $609.2$ & Quadratic lift coefficient term \\
$a_1$ & $-155.2$ & Linear lift coefficient term \\
$a_0$ & $15.212$ & Constant lift coefficient term \\
$\alpha_{\mathrm{switch}}$ & $14.5^\circ$ & Lift model switch point (linear to non-linear) \\
\bottomrule
\end{tabular}
\end{table}
\subsection{Translational Dynamics}
The angular rates and velocity of the aircraft in the body frame are collected in $\boldsymbol{\omega}_{b/e} =\begin{bmatrix}
    p & q & r
    \end{bmatrix}^T$ and $\boldsymbol{v}_b = \begin{bmatrix}
        u & v & w
    \end{bmatrix}^T$, respectively. The translational dynamics for the aircraft motion are described as
\begin{align*}
\dot{u} &= \frac{1}{m} \left( -m g \sin\theta + (F_{E1} + F_{E2}) + F_{A,x} \right) - (q w - r v),\\
\dot{v} &= \frac{1}{m} \left( m g \cos\theta \sin\phi + F_{A,y} \right) - (r u - p w), \\
\dot{w} &= \frac{1}{m} \left( m g \cos\theta \cos\phi + F_{A,z} \right) - (p v - q u),
\end{align*}
where the propulsive engine force is given as
\begin{equation*}
\boldsymbol{F}_{E1,b}=\begin{bmatrix} F_{E1} & 0 & 0 \end{bmatrix}^T,\qquad
\boldsymbol{F}_{E2,b}=\begin{bmatrix} F_{E2} & 0 & 0 \end{bmatrix}^T,
\end{equation*}
with the scalar thrusts $F_{E1} = \delta_{th1}\, m g$ and $F_{E2} = \delta_{th2}\,  m g$. The aerodynamic force in the body frame is represented as
\begin{equation*}
\boldsymbol{F}_A = \begin{bmatrix}
F_{A,x} & F_{A,y}  & F_{A,z}
\end{bmatrix}^T
= {}^b{\boldsymbol{R}}_{s} 
\begin{bmatrix}
- C_D\, \bar{q}\, S &
C_Y\, \bar{q}\, S &
- C_L\, \bar{q}\, S
\end{bmatrix}^T,
\end{equation*}
with the dynamic pressure, airspeed, angle of attack, and sideslip angle, respectively,
\begin{equation*}
\bar{q} = \tfrac{1}{2} \rho V_a^2, \quad V_a = \sqrt{u^2 + v^2 + w^2},\quad \alpha = \arctan\!\left( \frac{w}{u} \right),\quad \beta = \arcsin\!\left( \frac{v}{V_a} \right).
\end{equation*}
The lift coefficient is given by
\begin{equation*}
C_L =
\begin{cases}
n (\alpha - \alpha_{L0}) + 3.1\, \dfrac{S_t}{S}\, \alpha_t, &  \alpha \le \alpha_{switch},\\[2mm]
a_3 \alpha^3 + a_2 \alpha^2 + a_1 \alpha + a_0 + 3.1\, \dfrac{S_t}{S}\, \alpha_t, &  \alpha > \alpha_{switch},
\end{cases}
\end{equation*}
where 
\begin{equation*}
    \alpha_t = \alpha - \varepsilon + \delta_e + 1.3\,\frac{q\,l_t}{V_a}, \qquad \varepsilon = \frac{\partial{\varepsilon}}{\partial{\alpha}}(\alpha - \alpha_{L0}),
\end{equation*}
and the drag and side force coefficients are represented by
\begin{equation*}
C_D = 0.13 + 0.07\, (5.5\, \alpha + 0.654)^2,\qquad C_Y = -1.6\,\beta + 0.24\, \delta_r.
\end{equation*}
The rotation matrix from the stability to the body frame is expressed as
\begin{equation*}
    {}^b{\boldsymbol{R}}_s = \begin{bmatrix}\cos\alpha & 0 & -\sin\alpha\\
    0 & 1 & 0\\
    \sin\alpha & 0 & \cos\alpha
    \end{bmatrix}.
\end{equation*}

\subsection{Rotational Dynamics}
The rotational dynamics follow from Euler’s equation for a rigid body, which relates the applied moments to the angular accelerations, and are given as
\begin{equation*}
\begin{bmatrix}
\dot{p} \\ \dot{q} \\ \dot{r}
\end{bmatrix}
= \boldsymbol{I}_b^{-1} \left[
\boldsymbol{M}_{A_{cg,b}} + \boldsymbol{M}_{E_{cg,b}} - \boldsymbol{\omega}_{b/e} \times (\boldsymbol{I}_b \, \boldsymbol{\omega}_{b/e})
\right],
\end{equation*}
where
\begin{equation*}
\boldsymbol{\omega}_{b/e} = \begin{bmatrix} p \\ q \\ r \end{bmatrix}, \qquad \boldsymbol{I}_b = m
\begin{bmatrix}
40.07 & 0 & -2.0923 \\
0 & 64 & 0 \\
-2.0923 & 0 & 99.92
\end{bmatrix},
\end{equation*}
$\boldsymbol{M}_{A_{cg,b}}$ is the aerodynamic moment about CG in $F_b$ (body frame), and $\boldsymbol{M}_{E_{cg,b}}$ is the propulsive/engine moment about $F_b$. These moments are represented by
\begin{align*}
    \boldsymbol{M}_{E_{cg,b}} &= \boldsymbol{M}_{E_{cg1,b}} + \boldsymbol{M}_{E_{cg2,b}}, \\
    \boldsymbol{M}_{E_{cgi,b}} &= \boldsymbol{\mu}_{i,b} \times \boldsymbol{F}_{Ei,b},
\end{align*}
where the term $\boldsymbol{\mu}_{i,b}$ can be computed as 
\begin{equation*}
    \boldsymbol{\mu}_{i,b} = \begin{bmatrix}
        X_{CG} - X_{APTi}\\
        Y_{APTi} - Y_{CG}\\
        Z_{CG} - Z_{APTi}
    \end{bmatrix}.
\end{equation*}
 The aerodynamic moment about the CG in the body frame can be calculated as \begin{equation*}
    \boldsymbol{M}_{A_{cg,b}}  = \boldsymbol{M}_{A_{ac,b}} + \boldsymbol{F}_A \times (\boldsymbol{r}_{cg,b} - \boldsymbol{r}_{ac,b}),
 \end{equation*} where $\boldsymbol{r}_{cg,b} = \begin{bmatrix}
     X_{CG}&
     Y_{CG}&
     Z_{CG}
 \end{bmatrix}^T$, $\boldsymbol{r}_{ac,b} = \begin{bmatrix}
     X_{AC}&
     Y_{AC}&
     Z_{AC}
 \end{bmatrix}^T$ and
 \begin{equation*}
     \boldsymbol{M}_{A_{ac,b}} = \boldsymbol{C}_{M_{AC,b}}\,\bar{q}\,S\,\bar{c},
 \end{equation*} 
 with $\boldsymbol{C}_{M_{AC,b}} = \begin{bmatrix}
     C_{l_{ac}}&
     C_{m_{ac}}&
     C_{n_{ac}}
 \end{bmatrix}^T = \boldsymbol{\eta} + \frac{\partial{\boldsymbol{C}_M}}{\partial{\boldsymbol{\omega}_{b/e}}}\boldsymbol{\omega}_{b/e} + \frac{\partial {\boldsymbol{C}_M}}{\partial \boldsymbol{u}_a}\boldsymbol{u}_a$ and $\boldsymbol{u}_a = \begin{bmatrix}
\delta_a & \delta_e & \delta_r
 \end{bmatrix}^T$. The components of the $\boldsymbol{\eta}$ vector and the terms $\frac{\partial{\boldsymbol{C}_M}}{{\partial{\boldsymbol{\omega}_{b/e}}}}$, $\frac{\partial{\boldsymbol{C}_M}}{{\partial{\boldsymbol{u}_a}}}$ are defined as
\begin{equation*}
\eta_{11} = -1.4 \beta, \qquad \eta_{21} = -0.59 - \frac{3.1  (S_t  l_t)}{S  \bar{c}} (\alpha - \varepsilon), \qquad \eta_{31} = \left( 1 - \alpha \frac{180}{15\pi} \right) \beta,
\end{equation*}

\begin{equation*}
\frac{\partial \boldsymbol{C}_M}{\partial \boldsymbol{\omega}_{b/e}} = \frac{\bar{c}}{V_a}
\begin{bmatrix}
-11 & 0 & 5 \\
0 & -4.03 \cdot \frac{S_t l_t^2}{S \bar{c}^2} & 0 \\
1.7 & 0 & -11.5
\end{bmatrix}, \qquad
\frac{\partial \boldsymbol{C}_M}{\partial \boldsymbol{u}_a} =
\begin{bmatrix}
-0.6 & 0 & 0.22 \\
0 & -3.1 \cdot \frac{S_t l_t}{S \bar{c}} & 0 \\
0 & 0 & -0.63
\end{bmatrix}.
\end{equation*}

\subsection{Kinematic Equations}
The aircraft kinematics describe the time evolution of its orientation and position with respect to the inertial frame. The kinematic equations are divided into Euler angle kinematics and position kinematics. For $|\theta|<90^\circ$, the relationship between the body-axis angular rates and the Euler angle rates is given by
\begin{equation*}
\begin{bmatrix}
\dot{\phi} \\
\dot{\theta} \\
\dot{\psi}
\end{bmatrix}
=
\begin{bmatrix}
1 & \sin\phi \tan\theta & \cos\phi \tan\theta \\
0 & \cos\phi & -\sin\phi \\
0 & \sin\phi / \cos\theta & \cos\phi / \cos\theta
\end{bmatrix}
\begin{bmatrix}
p \\ q \\ r
\end{bmatrix}.
\end{equation*}
The position rates of the aircraft in the inertial frame $F_o$ are obtained by
expressing the body-frame velocity in the axes of $F_o$, and are given as
\begin{equation*}
\begin{bmatrix}\dot{x}\\ \dot{y}\\ \dot{z}\end{bmatrix}
={}^{o}\boldsymbol{R}_{b}\begin{bmatrix}u\\ v\\ w\end{bmatrix},
\qquad
{}^{o}\boldsymbol{R}_{b}=\big({}^{b}\boldsymbol{R}_{o}\big)^T,
\qquad
{}^{b}\boldsymbol{R}_{o}=\boldsymbol{R}_x(\phi)\,\boldsymbol{R}_y(\theta)\,\boldsymbol{R}_z(\psi),
\end{equation*}
where the elementary rotations are represented by
\begin{equation*}
\boldsymbol{R}_z(\psi)=\begin{bmatrix}\cos\psi & \sin\psi & 0\\ -\sin\psi & \cos\psi & 0\\ 0 & 0 & 1\end{bmatrix},\quad
\boldsymbol{R}_y(\theta)=\begin{bmatrix}\cos\theta & 0 & -\sin\theta\\ 0 & 1 & 0\\ \sin\theta & 0 & \cos\theta\end{bmatrix},\quad
\boldsymbol{R}_x(\phi)=\begin{bmatrix}1 & 0 & 0\\ 0 & \cos\phi & \sin\phi\\ 0 & -\sin\phi & \cos\phi\end{bmatrix}.
\end{equation*}
Since the earth is assumed to be flat and non-rotating, the axes of the inertial frame $F_o$ coincide in direction with those of the vehicle-carried frame of the RCAM model. The unit vector $\boldsymbol{i}_o$ is aligned with the runway and points in the along-track (landing) direction. The position coordinates $(x,y,z)$ of the aircraft's center of mass are measured from the touchdown point. A more detailed description of the aircraft dynamics can be found in the RCAM documentation~\cite{GARTEUR1995RCAM}.









\bibliographystyle{elsarticle-num} 
 \bibliography{cas-refs}
\end{document}